\documentclass[12pt,letterpaper]{article}
\usepackage[a4paper, total={7in, 10in}]{geometry}

\usepackage{graphicx}
\usepackage{helvet}
\usepackage{authblk}
\usepackage[colorlinks=true, allcolors=blue]{hyperref}
\usepackage{amsmath}
\usepackage{amssymb}
\usepackage{amsfonts}
\usepackage{booktabs}
\usepackage{multirow}
\usepackage{float}
\usepackage{rotating}
\usepackage{subcaption}
\usepackage{caption}
\usepackage{array}
\usepackage{tabularx}
\usepackage{makecell}
\usepackage{threeparttable}
\usepackage[utf8]{inputenc}
\usepackage[T1]{fontenc}
\usepackage{url}
\usepackage{microtype}
\usepackage{xcolor}
\usepackage{hyperref}
\usepackage[super,comma,sort&compress]{natbib}


\usepackage[right]{lineno}
\usepackage[title]{appendix}

\makeatletter
\renewcommand{\maketitle}{\bgroup\setlength{\parindent}{0pt}
\begin{flushleft}
  \textbf{\@title}

  \@author
\end{flushleft}\egroup}
\makeatother

\title{SDI-3D: Continuous Three-Dimensional Body--Brain Sleep Trajectories as Digital Biomarkers Derived from Single-Lead ECG}
\date{}

\author[1,2,\#]{Qingshuo Zhao}
\author[2,3,\#]{Donglin Xie}
\author[8]{Deyun Zhang}
\author[7]{Songchi Zhou}
\author[5]{Jingyu Wang}
\author[1]{Xu Cheng}
\author[1]{Shengyong Chen}
\author[1,*]{Yuxi Zhou}
\author[6,*]{Thomas Penzel}
\author[2,3,4,*]{Shenda Hong}
\affil[1]{Department of Computer Science, Tianjin University of Technology, Tianjin, China}
\affil[2]{National Institute of Health Data Science, Peking University, Beijing, China}
\affil[3]{Institute of Medical Technology, Peking University Health Science Center, Beijing, China}
\affil[4]{Institute for Artificial Intelligence, Peking University, Beijing, China}
\affil[5]{Department of Respiratory and Critical Care Medicine, Binzhou Medical University Hospital, Binzhou, China}
\affil[6]{Interdisciplinary Center of Sleep Medicine, Charité - Universitätsmedizin Berlin, Berlin, Germany}
\affil[7]{Department of Statistics and Data Science, Tsinghua University, Beijing, China}
\affil[8]{Heart Voice Medical Technology, Hefei, China}
\affil[$\#$]{These authors contributed equally}
\affil[*]{Co-corresponding authors. E-mail: hongshenda@pku.edu.cn;joy\_yuxi@pku.edu.cn;thomas.penzel@charite.de}
\begin{document}

\maketitle

\section*{ABSTRACT}
Polysomnography (PSG) is the clinical standard for sleep assessment, but its acquisition burden limits longitudinal monitoring. Existing sleep depth index (SDI) and single-lead electrocardiography-based SDI (ECG-SDI) frameworks compress sleep into a one-dimensional index ordered by non-rapid eye movement (NREM) depth, leaving rapid eye movement (REM) sleep without a natural position: fixed placement may obscure its distinct autonomic dynamics, whereas exclusion discards relevant information. We developed SDI-3D, which retains the Body sleep-depth coordinate based on NREM ordering and adds a Brain sleep-depth coordinate learned through REM/non-REM discrimination; together with time, they form a three-dimensional overnight trajectory. CFS, MESA, and MrOS were used for development, SHHS for external validation, and the paired BZ-CPAP cohort for treatment-response assessment. In SHHS, the Body coordinate preserved NREM ordering (Spearman $r=0.7689$), the Brain coordinate discriminated REM from non-REM sleep (area under the receiver operating characteristic curve, 0.8882), and 97.39\% of participants required both coordinates to retain at least 80\% of sleep-period variation. Compared with the conventional six-feature SDI representation, fused SDI-3D biomarkers improved 9 of 14 cohort--outcome comparisons, including six false-discovery-rate-significant gains. A fragmented trajectory phenotype was associated with poorer subjective sleep across cohorts and higher adjusted mortality risk in SHHS; paired analysis also detected CPAP-related biomarker changes. SDI-3D thus addresses the REM-positioning limitation of one-dimensional ECG-SDI and enables longitudinal sleep characterization from single-lead ECG, while remaining a supervised proxy rather than a direct measure of sleep physiology.\section*{KEYWORDS}
sleep depth; single-lead ECG; REM sleep; Body--Brain trajectory; digital biomarkers; CPAP response; longitudinal monitoring

\clearpage
\section*{INTRODUCTION}
Sleep organization is relevant to cardiovascular, metabolic, neurodegenerative, and mental health\cite{boyce2017rem,Wang2025,zhao2025effects}, creating a need for objective measurements that can be repeated beyond specialized laboratories. Polysomnography (PSG) remains the clinical standard but requires multiple sensors, trained staff, and laboratory infrastructure\cite{magalang2013agreement}. The American Academy of Sleep Medicine (AASM) framework reduces each 30-second epoch to Wake, N1, N2, N3, or rapid eye movement (REM) sleep\cite{berry2012aasm}. These labels are clinically useful, but they discretize gradual transitions and within-stage heterogeneity. Automated staging from electroencephalography (EEG), multimodal PSG, or electrocardiography (ECG) has improved substantially\cite{zhao2021dual,wang2025miass,radha2019sleep}; classification accuracy alone, however, does not provide a continuous description of overnight sleep organization.

Continuous indices were introduced to recover information suppressed by categorical staging. The odds ratio product and related spectral or ordinal approaches provide continuous EEG-based measures of sleep depth or arousability\cite{younes2015odds,meulenbrugge2026ordinal}. Our earlier SDI work used pairwise NREM ranking to construct a one-dimensional continuous sleep-depth index from multichannel PSG\cite{zhou2025continuous}; subsequent ECG-SDI work transferred the same scalar formulation to single-lead ECG, improving its compatibility with ambulatory measurement\cite{xie2026ecg}. SDI and ECG-SDI therefore established the feasibility of continuous one-dimensional sleep indexing, but their shared scalar axis is organized by NREM depth and has an inherent representational constraint: REM is neither an intermediate nor an extreme state on the SDI/ECG-SDI axis. Placing REM at any fixed position forces it onto this scalar axis, while excluding it discards stage-related ECG variation. Because REM has distinct autonomic patterns, this compression can lose REM-associated dynamics and cannot preserve both the NREM ordering used by SDI/ECG-SDI and REM-related information\cite{benkirane2022impact}.

The unresolved scientific gap is therefore specific. A single-lead ECG framework is still needed that retains the NREM ordering used by ECG-SDI while separating REM-associated autonomic variation, without claiming that either output directly reconstructs neural physiology. Corresponding trajectory biomarkers are also needed to test whether this separation contributes information for clinical association, prognostic stratification, and intervention tracking. Such measures would extend ECG-SDI from a scalar index to a description of how two complementary ECG-derived outputs evolve jointly through the night, consistent with the broader role of digital biomarkers as longitudinal proxy measures\cite{mesko2017digital,coravos2019developing,Williams2026}.

We therefore developed SDI-3D, which retains a Body sleep-depth coordinate (Body-SDI) corresponding to the NREM ordering used in SDI and ECG-SDI and introduces a complementary Brain sleep-depth coordinate (Brain-SDI) learned through REM/non-REM discrimination. The ordered Body-SDI and Brain-SDI values form a two-dimensional overnight trajectory summarized by a set of handcrafted and outcome-agnostic learned biomarkers. Both Body-SDI and Brain-SDI are supervised ECG-derived proxies; the term ``Brain-SDI'' denotes a model output rather than a direct cortical measurement, PSG ground truth, or intrinsic physiological dimension. Using four National Sleep Research Resource cohorts~\cite{zhang2018national} and an independent paired CPAP cohort, we evaluated coordinate validity and complementarity, incremental information beyond conventional SDI features, exploratory trajectory phenotypes and prognosis, and responsiveness to treatment.

Our contributions are threefold:
\begin{enumerate}
\renewcommand{\labelenumi}{(\roman{enumi})}
\item A dual-coordinate formulation that resolves REM positioning while preserving NREM ordering.
\item A trajectory biomarker framework that summarizes joint Body--Brain dynamics without assigning physiological meaning to individual learned dimensions.
\item A multi-cohort evaluation encompassing fully held-out external validation, comparison with scalar SDI, phenotype and survival analyses, and paired intervention-response assessment.
\end{enumerate}
These contributions are specific to SDI-3D; SDI and ECG-SDI provide the methodological background from which the present representational problem arises.

\section*{RESULTS}
\begin{figure}[!htbp]
\centering
\includegraphics[width=0.95\textwidth,height=0.78\textheight,keepaspectratio]{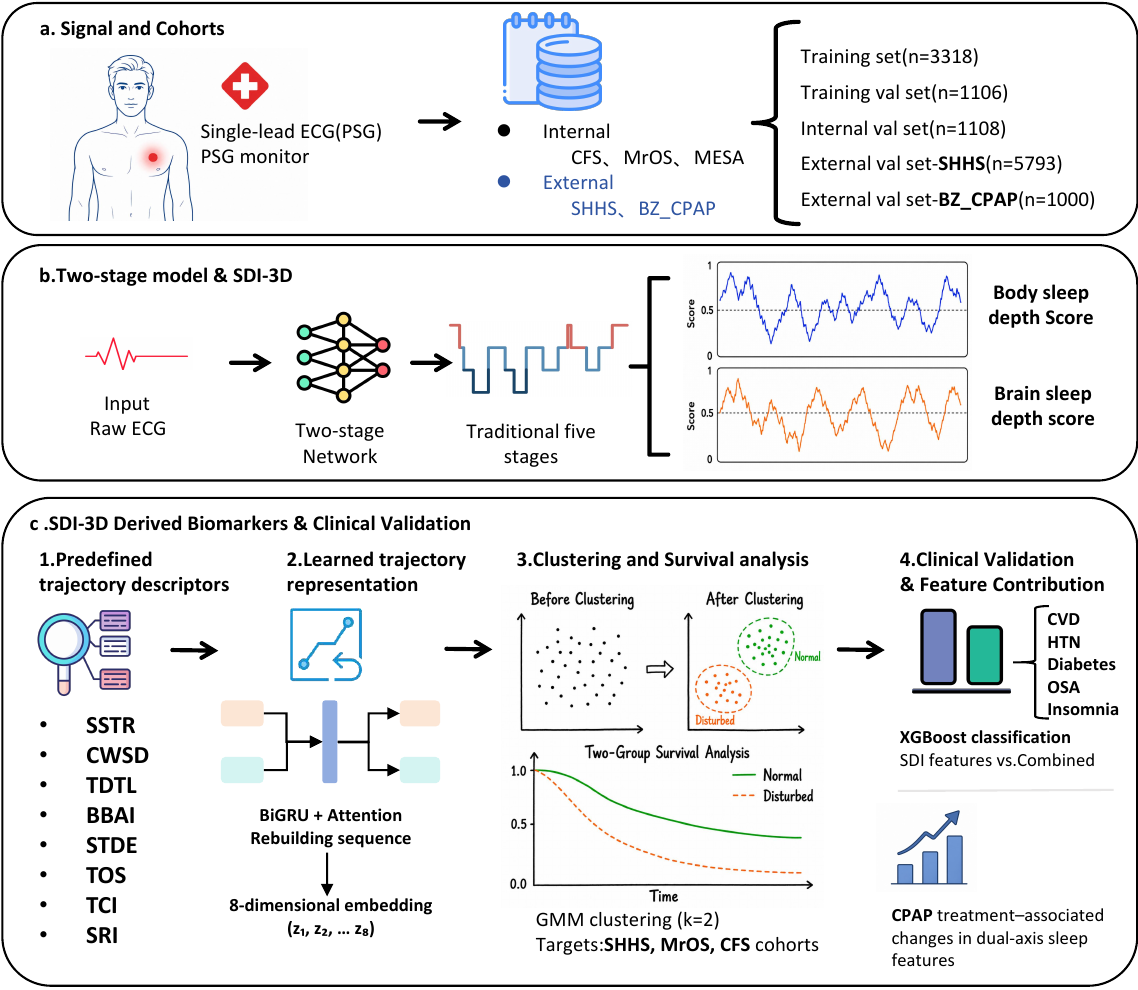}
\caption{\textbf{Overview of the SDI-3D trajectory representation.}
(a) CFS, MESA, and MrOS were used for backbone pretraining, task-specific model development, and internal evaluation; SHHS was held out for external validation. (b) A CNN--Transformer backbone pretrained exclusively on the three development cohorts produces a hypnogram and complementary Body and Brain sleep-depth coordinates. No SHHS data were used to pretrain or adapt the model. (c) Handcrafted trajectory descriptors and outcome-agnostic embeddings support exploratory clinical discrimination, clustering, and survival analysis.}
\label{fig:framework_overview}
\end{figure}

The study proceeded from coordinate validation to incremental biomarker evaluation, trajectory phenotyping and prognosis, and treatment response. CFS, MESA, and MrOS supported model development; SHHS remained excluded from pretraining, adaptation, model selection, and hyperparameter tuning. The complete workflow is shown in Figure~\ref{fig:framework_overview}.

\subsection*{SDI-3D Coordinate Validity and Complementarity}
\begin{figure}[!htbp]
\centering
\includegraphics[page=1,width=0.95\textwidth,height=0.78\textheight,keepaspectratio]{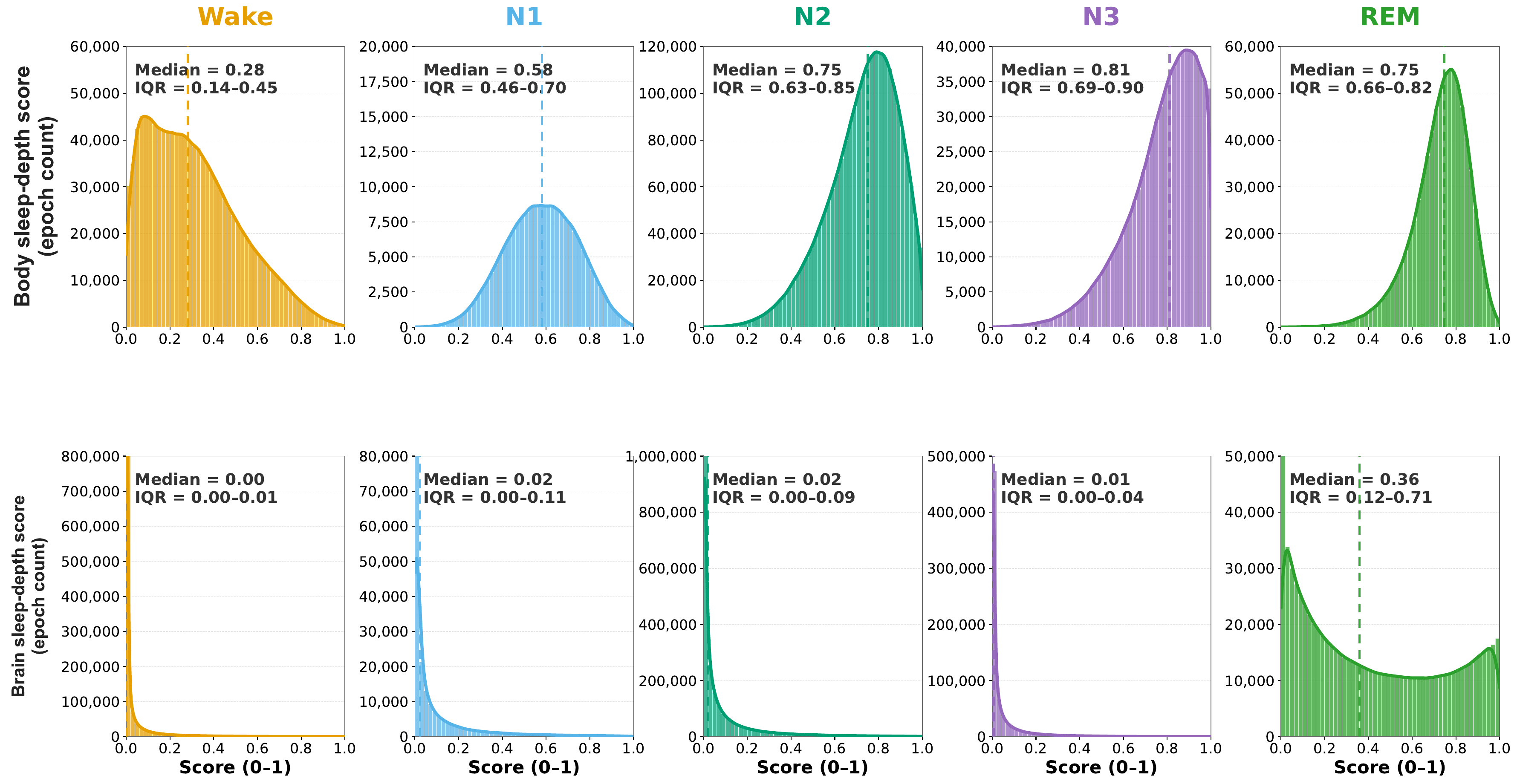}
\caption{\textbf{Body and Brain sleep-depth score distributions across sleep stages.}
Histograms show epoch-level Body sleep-depth scores (upper row) and Brain sleep-depth scores (lower row). Dashed lines indicate medians; scores are normalized to $[0,1]$.}
\label{fig:depth_distribution}
\end{figure}

The two supervised outputs retained their intended behavior during fully held-out SHHS evaluation. REM discrimination achieved an area under the receiver operating characteristic curve (AUC) of 0.8882, while the Body coordinate preserved NREM ordering (Spearman $r=0.7689$; Supplementary Table~\ref{tab:sleep_performance}). Stage distributions further showed why a separate coordinate was required: Body progressed across NREM stages but overlapped REM, whereas REM-labeled epochs extended to higher values on the Brain sleep-depth coordinate (Figure~\ref{fig:depth_distribution}). These outputs are ECG-derived proxies and are not equivalent to PSG labels or neural physiological dimensions.

Participant-level principal component analysis (PCA) in SHHS showed that the median variance split was 59.26\% for the first component and 40.74\% for the second; 5,630 of 5,781 participants (97.39\%) required both components to retain at least 80\% of sleep-period variation. Sensitivity analyses across epoch selections and scaling retained substantial second-component variation (Supplementary Table~\ref{tab:pca_dimensionality}). PCA evaluates linear compressibility and does not establish intrinsic physiological dimensionality.

Analyses using independent PSG-derived markers provided complementary validation. After adjustment for overnight time and, for the NREM analyses, sleep stage, the Body coordinate provided greater conditional explanatory value for NREM EEG spectral markers, whereas the Brain sleep-depth coordinate provided greater conditional explanatory value for REM-period electrooculographic markers, including low-frequency activity and root mean square amplitude (Table~\ref{tab:coordinate_incremental_r2}; all paired comparisons $p<0.001$). This crossover supports the complementary information captured by the two ECG-derived coordinates under the prespecified PSG probes, without implying biological independence or direct equivalence to EEG or EOG physiology. Participant-level coordinate correlations and marginal associations with the EEG, EOG, and chin EMG markers are reported separately in Supplementary Table~\ref{tab:coordinate_psg_correlations}.
\begin{table}[!htbp]
\begin{nolinenumbers}
\centering
\caption{Conditional incremental explanatory value of the two coordinates for PSG markers}
\label{tab:coordinate_incremental_r2}
\footnotesize
\renewcommand{\arraystretch}{1.05}
\setlength{\tabcolsep}{4pt}
\begin{tabularx}{\textwidth}{>{\raggedright\arraybackslash}X c c >{\raggedright\arraybackslash}X >{\raggedright\arraybackslash}X c}
\toprule
PSG marker & Subset & $n$ & Body after REM, $\Delta R^2$ & REM after Body, $\Delta R^2$ & Larger increment\\
\midrule
EEG spectral slope, primary & NREM & 5,781 & 9.53\% (4.29\%--15.77\%) & 1.07\% (0.25\%--3.42\%) & Body\\
EEG spectral slope, secondary & NREM & 5,781 & 9.76\% (4.61\%--16.15\%) & 1.15\% (0.25\%--3.25\%) & Body\\
EOG low-frequency activity & REM & 5,565 & 0.84\% (0.19\%--2.50\%) & 2.63\% (0.68\%--6.61\%) & REM\\
EOG RMS & REM & 5,565 & 0.90\% (0.20\%--2.62\%) & 2.96\% (0.73\%--7.06\%) & REM\\
\bottomrule
\end{tabularx}
\vspace{0.35em}

\begin{minipage}{0.98\textwidth}
\scriptsize
Values are participant-level medians (IQR). Conditional $\Delta R^2$ is the partial $R^2$ gained by adding one coordinate to a model already containing the other. EEG models additionally adjusted for NREM stage; all models adjusted for linear, quadratic, and cubic overnight time trends. All paired Body-versus-REM comparisons were significant by Wilcoxon signed-rank test ($p<0.001$). RMS, root mean square.
\end{minipage}
\end{nolinenumbers}
\end{table}

\subsection*{Incremental Trajectory Information Beyond One-Dimensional SDI}
\begin{figure}[!htbp]
\centering
\includegraphics[width=0.85\textwidth,height=0.78\textheight,keepaspectratio]{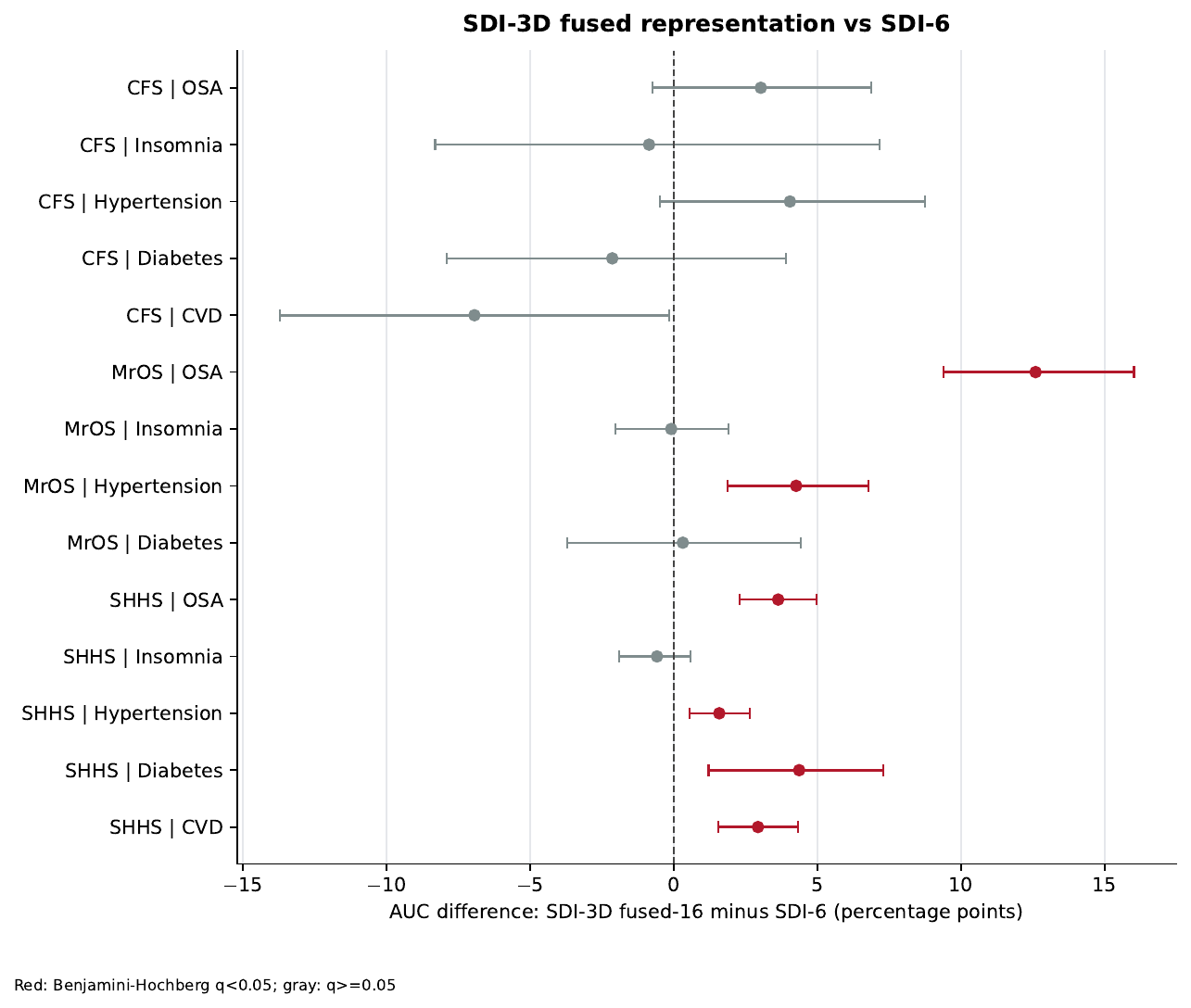}
\caption{\textbf{Cross-validated AUC differences between fused SDI-3D and SDI-6.}
Points show the AUC of the fused 16-feature SDI-3D representation minus that of the six conventional SDI features, expressed in percentage points; error bars are 95\% paired participant-bootstrap confidence intervals. Red estimates remained significant after Benjamini--Hochberg correction across all within-cohort representation comparisons ($q<0.05$); gray estimates did not. MrOS did not provide the CVD outcome used in this analysis.}
\label{fig:sdi3d_auc_forest}
\end{figure}

To compare the clinical information captured by the different representations under a common evaluation framework, we used each fixed, participant-level feature set as input to a standardized XGBoost outcome probe. The SDI-6 and SDI-3D biomarkers themselves were computed before this analysis and required no outcome-specific training; the reported AUCs therefore quantify the discriminative performance of the fitted downstream probes rather than an intrinsic AUC of the biomarkers themselves. In the within-cohort analysis, separate probes were fitted and evaluated using identical participant-level five-fold cross-validation splits for every feature set and outcome. Under this design, the standalone SDI-3D-16 representation yielded a higher out-of-fold AUC than SDI-6 in 9 of 14 cohort--outcome comparisons; six gains remained significant after false-discovery-rate correction, and no decrease was significant (Figure~\ref{fig:sdi3d_auc_forest}). When the six SDI features were retained and the 16 SDI-3D biomarkers were added to form the combined 22-feature representation, AUC increased in 10 of 14 comparisons, with seven FDR-significant gains. These findings indicate outcome-dependent incremental information rather than uniformly superior discrimination across all outcomes. We additionally performed a distinct external-transfer analysis in which the outcome probes were trained exclusively on pooled CFS and MrOS data, frozen, and applied once to SHHS without refitting or access to SHHS outcome labels. This transfer analysis showed improved discrimination for obstructive sleep apnea and hypertension, a small nonsignificant change for diabetes, and lower performance for insomnia, for which outcome definitions differed across cohorts. Because the within-SHHS and external-transfer analyses used different probe-training populations, their absolute SHHS AUCs are not expected to be identical despite using the same predefined feature sets. Complete within-cohort and external-transfer estimates are reported in Tables~\ref{tab:sdi3d_auc_comparison} and \ref{tab:sdi3d_external_transfer}, respectively.

\begin{table}[!htbp]
\centering
\caption{\textbf{Cohort-specific out-of-fold AUC comparison of fused SDI-3D and SDI-6.}}
\label{tab:sdi3d_auc_comparison}
\resizebox{\textwidth}{!}{%
\begin{tabular}{llrrrrrr}
\toprule
Cohort & Outcome & $n$ & Events & SDI-6 AUC & Fused-16 AUC & $\Delta$AUC, pp (95\% CI) & BH $q$ \\
\midrule
CFS & OSA          & 726  & 278  & 0.644 & 0.674 & $+3.03$ ($-0.72$, $+6.87$)  & 0.207 \\
CFS & Insomnia     & 401  & 51   & 0.711 & 0.703 & $-0.86$ ($-8.30$, $+7.17$)  & 0.971 \\
CFS & Hypertension & 726  & 246  & 0.598 & 0.639 & $+4.05$ ($-0.49$, $+8.74$)  & 0.151 \\
CFS & Diabetes     & 723  & 98   & 0.605 & 0.584 & $-2.14$ ($-7.90$, $+3.91$)  & 0.609 \\
CFS & CVD          & 724  & 89   & 0.646 & 0.577 & $-6.93$ ($-13.71$, $-0.16$) & 0.099 \\
MrOS & OSA          & 2807 & 2322 & 0.567 & 0.693 & $+12.59$ ($+9.38$, $+16.02$) & 0.005 \\
MrOS & Insomnia     & 2799 & 569  & 0.682 & 0.681 & $-0.09$ ($-2.03$, $+1.92$)  & 0.973 \\
MrOS & Hypertension & 2806 & 1394 & 0.496 & 0.539 & $+4.26$ ($+1.86$, $+6.76$)  & 0.005 \\
MrOS & Diabetes     & 2806 & 369  & 0.544 & 0.548 & $+0.32$ ($-3.71$, $+4.43$)  & 0.971 \\
SHHS & OSA          & 5793 & 2970 & 0.613 & 0.649 & $+3.64$ ($+2.31$, $+4.97$)  & 0.005 \\
SHHS & Insomnia     & 5671 & 1725 & 0.621 & 0.616 & $-0.58$ ($-1.89$, $+0.59$)  & 0.546 \\
SHHS & Hypertension & 5793 & 2470 & 0.624 & 0.640 & $+1.59$ ($+0.55$, $+2.64$)  & 0.016 \\
SHHS & Diabetes     & 5521 & 405  & 0.572 & 0.616 & $+4.37$ ($+1.21$, $+7.28$)  & 0.020 \\
SHHS & CVD          & 5037 & 1195 & 0.629 & 0.658 & $+2.93$ ($+1.56$, $+4.33$)  & 0.005 \\
\bottomrule
\end{tabular}}
\begin{minipage}{0.98\textwidth}
\scriptsize
AUCs are pooled participant-level out-of-fold estimates from identical stratified five-fold splits. $\Delta$AUC is fused SDI-3D minus SDI-6 in percentage points (pp). Confidence intervals and two-sided $p$ values used 2,000 paired bootstrap samples; $q$ values use Benjamini--Hochberg correction across the 56 within-cohort representation comparisons.
\end{minipage}
\end{table}
\begin{table}[!htbp]
\centering
\caption{\textbf{CFS--MrOS development to SHHS external transfer.}}
\label{tab:sdi3d_external_transfer}
\resizebox{\linewidth}{!}{\begin{tabular}{lrrrrr}
\toprule
Outcome & SHHS $n$ & SDI-6 AUC & Fused-16 AUC & $\Delta$AUC, pp (95\% CI) & BH $q$ \\
\midrule
OSA          & 5793 & 0.515 & 0.621 & $+10.65$ ($+8.57$, $+12.70$) & 0.0018 \\
Insomnia     & 5671 & 0.592 & 0.554 & $-3.87$ ($-5.95$, $-1.92$)   & 0.0029 \\
Hypertension & 5793 & 0.501 & 0.559 & $+5.84$ ($+3.83$, $+7.86$)   & 0.0018 \\
Diabetes     & 5521 & 0.479 & 0.501 & $+2.15$ ($-2.34$, $+6.54$)   & 0.3338 \\
\bottomrule
\end{tabular}}
\end{table}

\begin{figure}[H]
\centering
\includegraphics[width=0.95\textwidth,height=0.78\textheight,keepaspectratio]{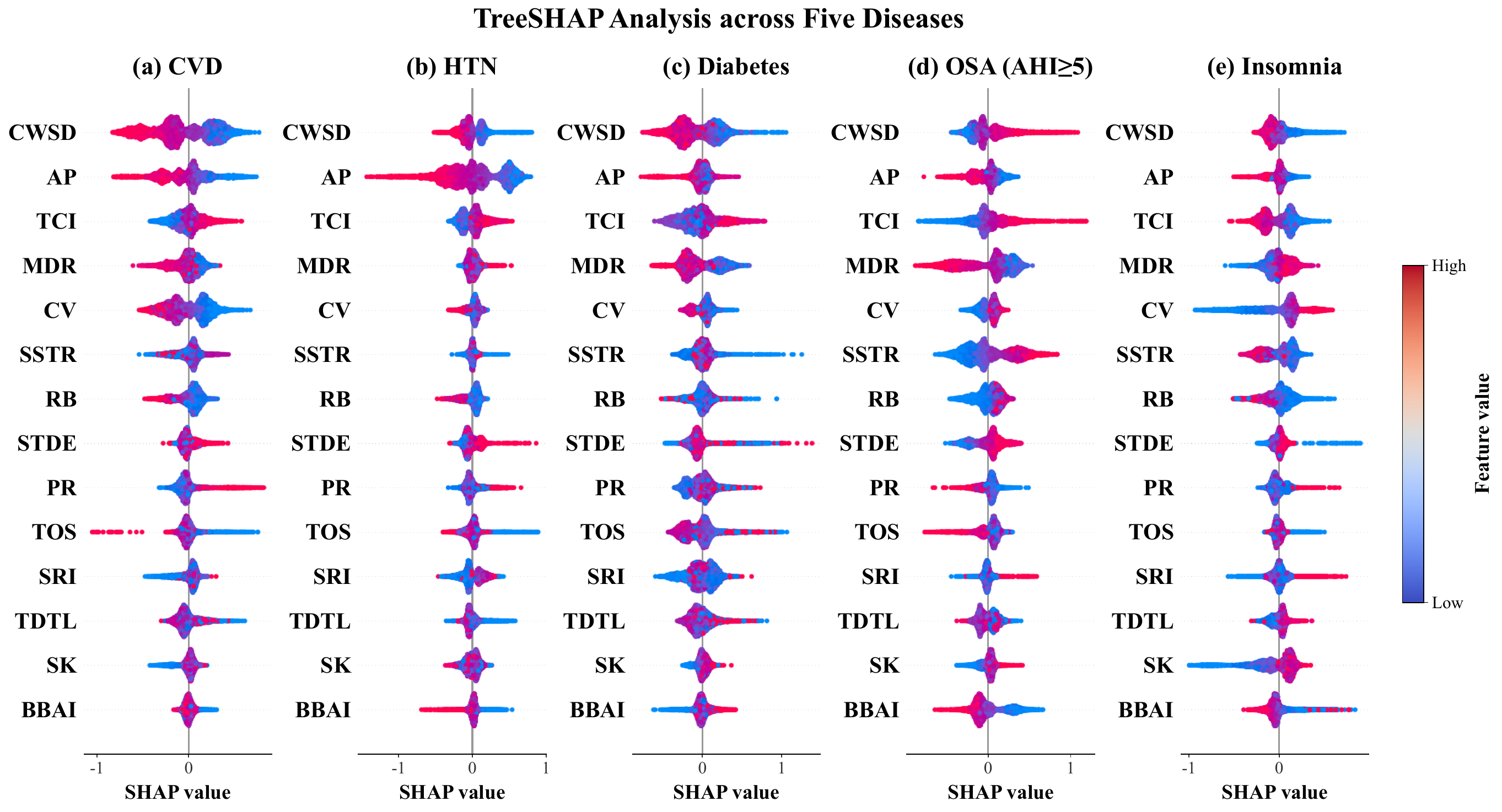}
\caption{\textbf{SHAP analysis of fused SDI-6 and SDI-3D models across five disease outcomes.}
Each panel shows the SHAP-value distributions of features used by the fused model for the corresponding SHHS outcome. Positive and negative SHAP values indicate contributions that increase or decrease the model output for the positive class, respectively. Point color represents the standardized feature value, ranging from low (blue) to high (red). Non-zero SDI-3D attributions indicate that the fitted models used trajectory information in addition to conventional SDI features.}
\label{fig:appendix_shap_analysis}
\end{figure}

\paragraph{Feature attribution in the fused SDI and SDI-3D models.}
To determine whether the SDI-3D trajectory biomarkers contributed meaningfully when conventional SDI information was retained, we calculated SHAP values for disease-prediction models jointly incorporating the SDI-6 and SDI-3D feature sets in SHHS. The preceding AUC comparisons evaluated whether adding SDI-3D improved overall discrimination; the SHAP analysis addressed a complementary question---whether the fitted fusion models actually used the SDI-3D inputs when generating participant-level predictions. Across obstructive sleep apnea, insomnia, hypertension, diabetes, and cardiovascular disease, multiple SDI-3D biomarkers received non-zero attributions alongside conventional SDI features, and their attribution distributions differed across outcomes (Figure~\ref{fig:appendix_shap_analysis}). Thus, the SDI-3D features were not simply retained as unused auxiliary variables or statistical decoration within the fused representation.

Together with the predictive comparisons, these attribution patterns provide complementary evidence for the role of SDI-3D in the fused models: the performance analysis quantifies the change in discrimination, whereas SHAP shows how trajectory-derived variables participate in the resulting predictions. The disease-specific attribution profiles further indicate that the fusion models did not rely on one universal trajectory feature across all outcomes. Because correlated predictors can share or redistribute attribution, however, SHAP rankings should not be interpreted as absolute measures of biological importance. The analysis describes model behavior and does not establish causal effects, direct physiological mechanisms, or the standalone diagnostic value of individual biomarkers.

\begin{figure}[H]
\centering
\includegraphics[width=0.94\textwidth,height=0.32\textheight,keepaspectratio]{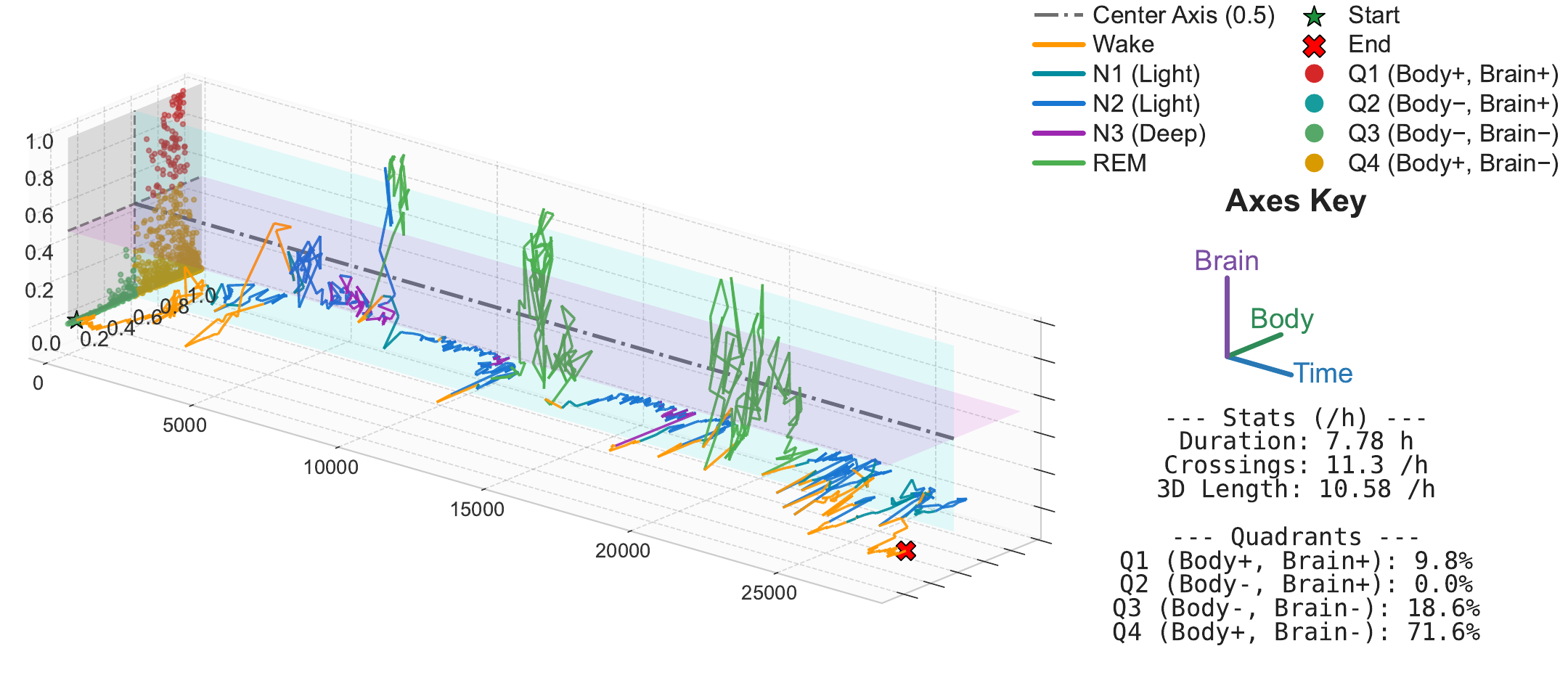}
 
\vspace{0.5em}

\includegraphics[width=0.98\textwidth,height=0.39\textheight,keepaspectratio]{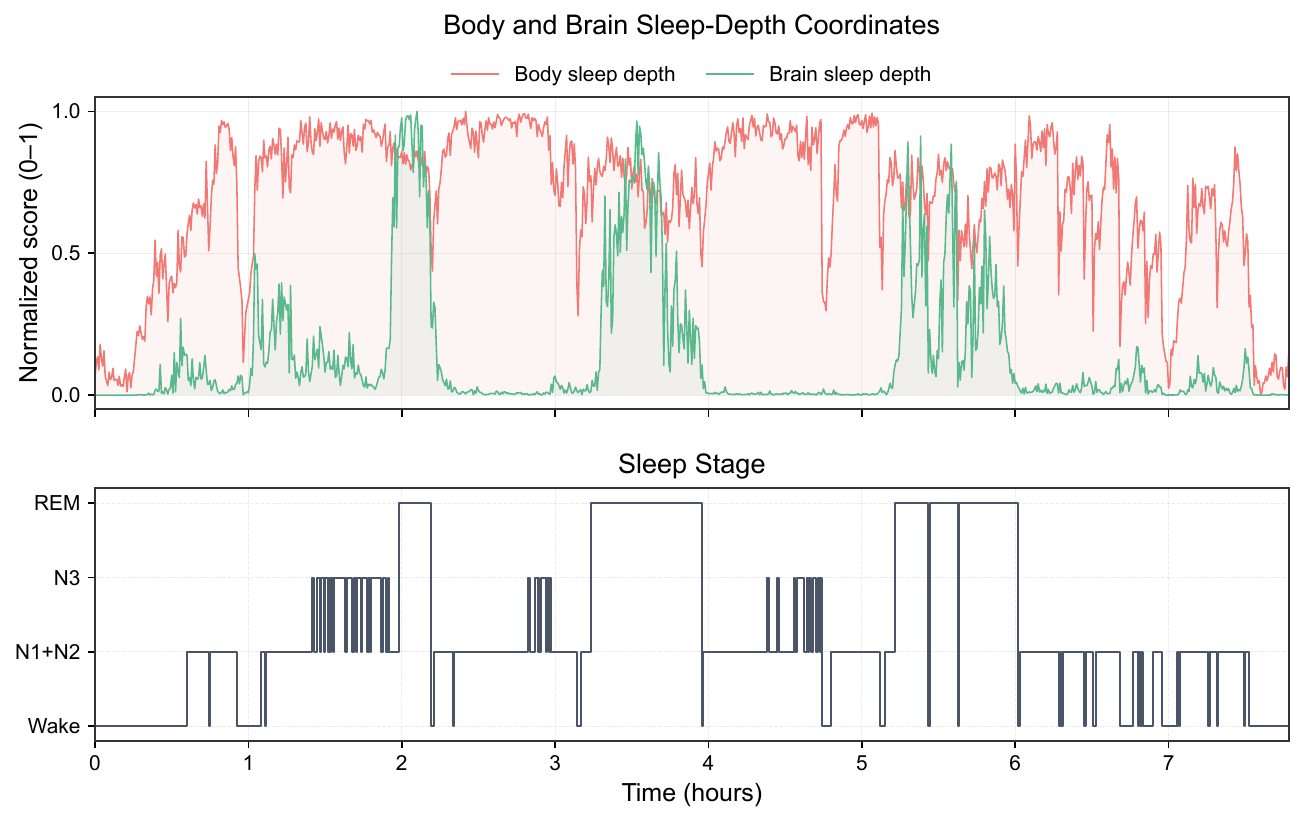}
\caption{\textbf{Individual illustration of Body--Brain trajectory organization.} The three-dimensional trajectory (top) shows time, Body sleep depth, and Brain sleep depth, with segments colored by expert sleep stage. The lower panel shows the two coordinate time series and the corresponding expert-scored hypnogram for SHHS-200419. Together, the views illustrate state occupancy and overnight organization; this qualitative example does not establish individual diagnostic accuracy.}
\label{fig:similar_sdi_200419}\label{fig:body_rem_200419}
\label{fig:similar_sdi}\label{fig:similar_body_rem}
\end{figure}

\paragraph{Individual illustration.} SHHS-200419 provides a qualitative view of joint coordinate geometry and its temporal relationship to expert-scored sleep stages (Figure~\ref{fig:body_rem_200419}). The example motivates trajectory-level summaries but does not establish individual diagnostic accuracy. Three additional cases illustrating complementary trajectory patterns are provided in Appendix~\ref{app:additional_cases}.

\clearpage

SHHS-200419 is the healthy-control illustration. Its Body--Brain trajectory concentrates predominantly in the high-Body, low-Brain region and repeatedly returns to this region between excursions toward higher Brain sleep-depth values. This organization is easier to recognize when the three-dimensional geometry, coordinate time series, and sleep-stage hypnogram are viewed together. This case provides a qualitative reference pattern rather than a normative template.

\subsection*{Trajectory Phenotypes, Clinical Associations, and Prognosis}
\begin{figure}[!htbp]
\centering
\includegraphics[width=0.95\textwidth,height=0.78\textheight,keepaspectratio]{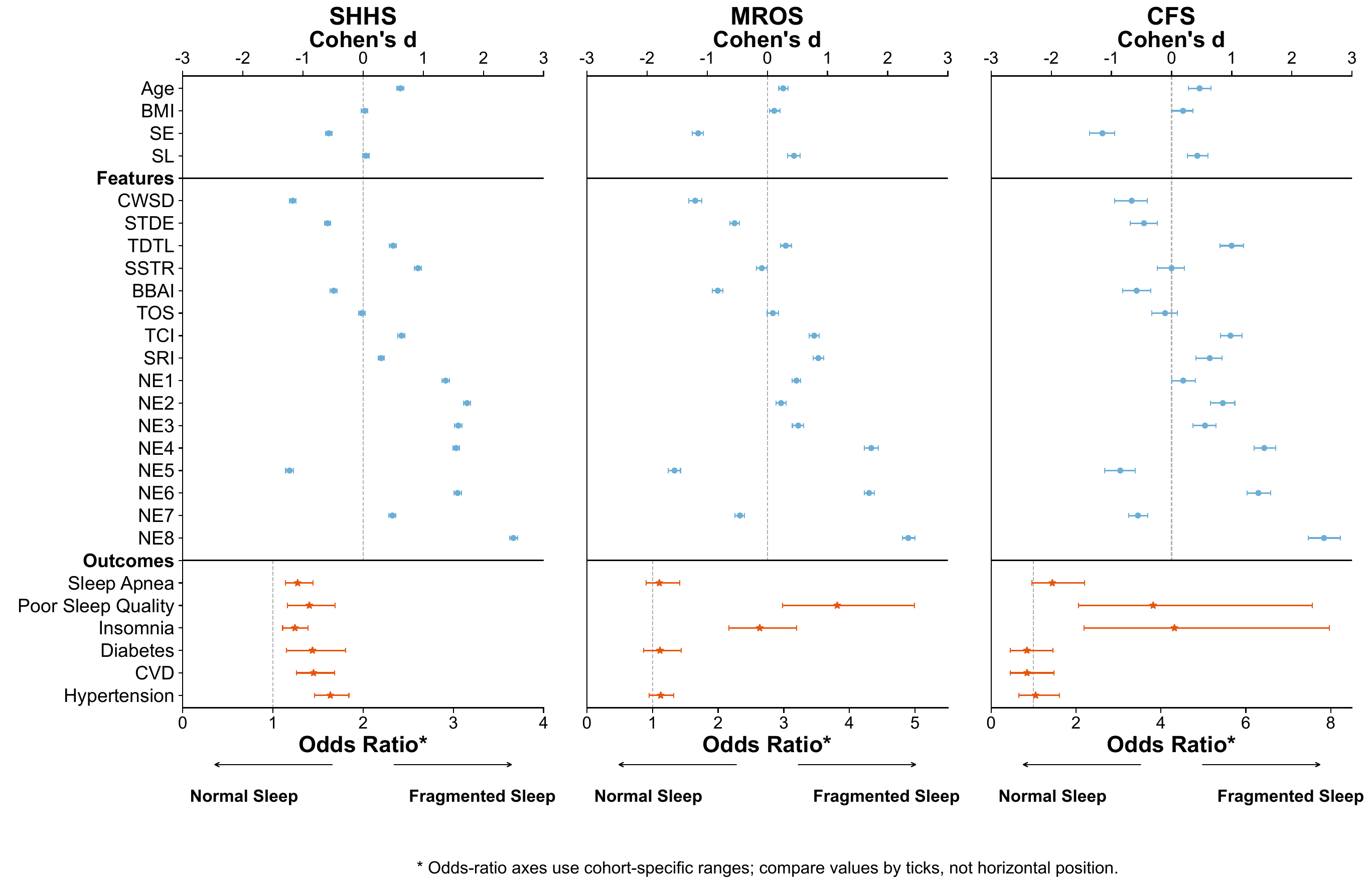}
\caption{\textbf{Phenotype-associated effect sizes across three cohorts.}
Forest plots show Cohen's $d$ for continuous measures and adjusted odds ratios for clinical outcomes, with 95\% bootstrap confidence intervals. Odds ratios compare Fragmented with Normal Sleep and adjust for age, BMI, and sex when nonconstant. Components were defined separately in each cohort using the prespecified $K=2$, 16-feature framework; ``Normal Sleep'' denotes the relatively preserved component and is not a clinical diagnosis. Dashed lines denote null effects.}
\label{fig:normal_disturbed}
\end{figure}

Prespecified two-component Gaussian mixture models fitted separately in CFS, MrOS, and SHHS identified relatively preserved and fragmented trajectory phenotypes with high mean assignment probabilities (0.960--0.989). Across cohorts, the fragmented phenotype showed lower sleep efficiency and a recurring multivariate pattern of altered trajectory organization; it was also associated with poorer subjective sleep quality and insomnia after covariate adjustment (Figure~\ref{fig:normal_disturbed}). Because the components were cohort specific, the labels describe relative analytic patterns rather than universal subtypes or clinical diagnoses.

CFS illustrates the importance of covariate interpretation. The fragmented component was older and had higher crude diabetes, cardiovascular disease, and hypertension prevalence, but these associations attenuated substantially after age adjustment and remained unsupported in family-clustered analyses (Table~\ref{tab:cfs_sequential_adjustment}). Sub-unity adjusted estimates therefore do not indicate protection.

\begin{figure}[!htbp]
\centering
\includegraphics[page=1,width=0.95\textwidth,height=0.78\textheight,keepaspectratio]{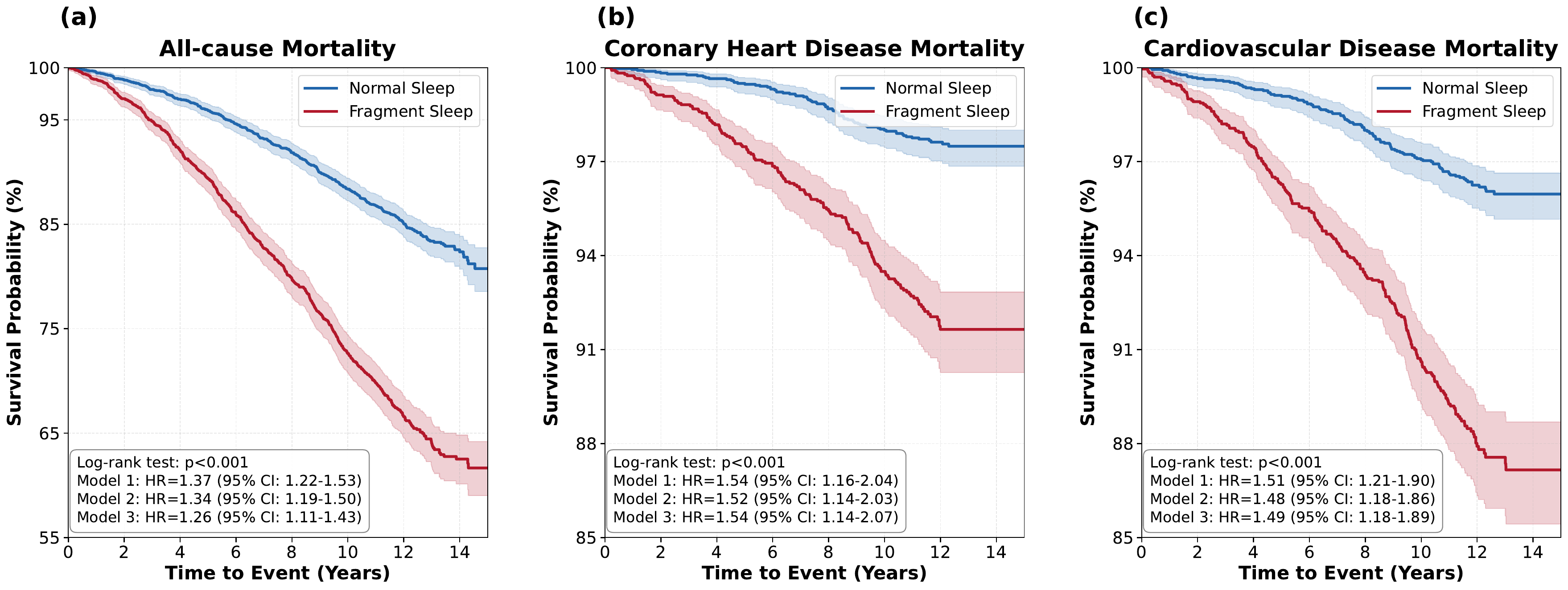}
\caption{\textbf{Survival analysis of SHHS sleep phenotypes.}
Kaplan--Meier curves show all-cause, coronary heart disease, and cardiovascular disease mortality with 95\% confidence intervals. Insets report hazard ratios from three progressively adjusted Cox models.}
\label{fig:survival_analysis}
\end{figure}

In SHHS, survival records covered 5,791 participants over a median 11.80 years. The fragmented phenotype had lower unadjusted survival and retained a higher all-cause mortality rate after adjustment for demographic factors, smoking, diabetes, apnea burden, and total sleep time (hazard ratio 1.26, 95\% CI 1.11--1.43; $p=0.00024$). Cause-specific coronary and cardiovascular mortality showed concordant adjusted associations (Figure~\ref{fig:survival_analysis}). These observational results support prognostic relevance.

The complete CFS adjustment and clinical-group trajectory results are reported in Tables~\ref{tab:cfs_sequential_adjustment} and \ref{tab:stats_three_group}. Full cohort-specific feature and outcome estimates are reported in Supplementary Tables~\ref{tab:cohort_comparison}, \ref{tab:cohort_comparison_cfs}, and \ref{tab:cohort_comparison_mros}.
\begin{table}[!htbp]
\centering
\caption{\textbf{Sequential adjustment of CFS disease associations.} Odds ratios compare Fragmented with relatively preserved/Normal Sleep. Wald confidence intervals are reported to facilitate comparison across sequential adjustment models; the primary forest plot uses 500-sample percentile bootstrap confidence intervals and yields the same point estimates for the fully adjusted models.}
\label{tab:cfs_sequential_adjustment}
\resizebox{\textwidth}{!}{%
\begin{tabular}{lccccc}
\toprule
Outcome & Normal & Fragmented & Crude OR (95\% CI) & Age-adjusted OR (95\% CI) & Fully adjusted OR (95\% CI) \\
\midrule
Diabetes & 12.3\% & 17.8\% & 1.54 (0.96--2.47) & 1.00 (0.60--1.66) & 0.84 (0.49--1.47) \\
CVD & 11.0\% & 16.5\% & 1.59 (0.98--2.59) & 0.93 (0.54--1.59) & 0.85 (0.49--1.46) \\
Hypertension & 30.6\% & 44.7\% & 1.84 (1.29--2.61) & 1.16 (0.76--1.76) & 1.05 (0.68--1.62) \\
\bottomrule
\end{tabular}
}

\vspace{0.4em}
\footnotesize Fully adjusted models include age, BMI, and sex.
\end{table}
\begin{table}[!htbp]
\centering
\caption{Descriptive statistics and Kruskal--Wallis test results for Body--Brain trajectory indicators}
\label{tab:stats_three_group}
\resizebox{\textwidth}{!}{
\begin{tabular}{ccccccc}
\hline
Indicator & Normal (Mean$\pm$SD) & OSA (Mean$\pm$SD) & Insomnia (Mean$\pm$SD) & $H$ & $p$ & Significance \\
\hline
Duration (h) & $7.31 \pm 0.64$ & $7.30 \pm 0.62$ & $7.34 \pm 0.58$ & 1.82 & 0.404 & n.s. \\
Q1 \% & $9.07 \pm 5.16$ & $7.70 \pm 4.56$ & $8.26 \pm 4.76$ & 81.83 & <0.001 & *** \\
Q2 \% & $0.05 \pm 0.24$ & $0.05 \pm 0.17$ & $0.04 \pm 0.20$ & 4.01 & 0.135 & n.s. \\
Q3 \% & $22.69 \pm 11.23$ & $27.09 \pm 12.40$ & $26.85 \pm 12.37$ & 199.04 & <0.001 & *** \\
Q4 \% & $68.19 \pm 10.36$ & $65.16 \pm 11.40$ & $64.84 \pm 11.40$ & 105.03 & <0.001 & *** \\
Crossings /h & $13.75 \pm 4.57$ & $14.88 \pm 5.25$ & $13.35 \pm 4.73$ & 92.96 & <0.001 & *** \\
Trajectory Length /h & $12.05 \pm 1.83$ & $12.06 \pm 1.99$ & $11.76 \pm 1.82$ & 16.22 & 0.0003 & *** \\
\hline
\end{tabular}
}
\vspace{0.5em}
\footnotesize{\textit{Note}: n.s. = not significant; *** $p<0.001$.}
\end{table}

\subsection*{Treatment Responsiveness in the Paired BZ-CPAP Cohort}
The BZ-CPAP cohort included 500 participants, each contributing two matched recordings: one before and one after CPAP treatment (1,000 recordings in total). Body-coordinate, Brain-coordinate, and joint-trajectory biomarkers were compared within participants using paired tests with false-discovery-rate correction. The paired comparisons detected changes in coordinate distributions and joint trajectory organization after treatment. The paired design demonstrates responsiveness to an intervention but does not by itself establish normalization, mechanism, or long-term benefit. Feature-level effect sizes and multiplicity-adjusted results are shown in Supplementary Figure~\ref{fig:cpap_pre_post}, with definitions and statistical procedures provided in Supplementary Section~\ref{app:cpap_details}.

\subsection*{Real-World Feasibility of Home SDI-3D Monitoring}
\begin{figure}[!htbp]
\centering
\includegraphics[width=1\textwidth,height=1\textheight,keepaspectratio]{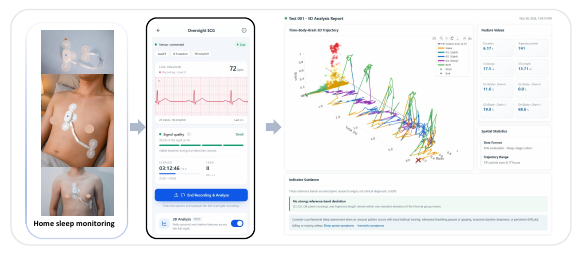}

\caption{\textbf{End-to-end application of SDI-3D in home sleep monitoring.}
A wearable single-lead ECG device is used during routine home sleep. The recording is uploaded for automated signal-quality assessment, SDI-3D inference, and reconstruction of the overnight Body--Brain trajectory. A structured report summarizes usable ECG, coordinate occupancy, and prespecified trajectory biomarkers. The displayed report is a representative deployment example and is not intended as a standalone diagnosis or replacement for polysomnography.}
\label{fig:home_application}
\end{figure}

To demonstrate the end-to-end use of SDI-3D outside the sleep laboratory, we applied the frozen inference and trajectory-analysis pipeline to an overnight single-lead ECG recording acquired under routine home conditions. Following automated signal-quality assessment, usable ECG segments were processed without access to PSG signals or manually scored sleep stages. The pipeline reconstructed the overnight Body--Brain trajectory and generated a structured report summarizing recording quality, coordinate occupancy, and prespecified trajectory biomarkers (Figure~\ref{fig:home_application}).

This application demonstrates the technical feasibility of acquiring, processing, and reporting SDI-3D measurements in a home-monitoring workflow. It is intended as a real-world deployment demonstration rather than evidence of diagnostic equivalence to PSG or independent identification of a specific sleep disorder.

\clearpage
\section*{METHODS}
\subsection*{Cohorts and Study Design}
Four PSG cohorts from the National Sleep Research Resource\cite{zhang2018national} provided single-lead ECG and expert AASM labels. CFS ($n=726$)\cite{redline1995familial}, MESA ($n=1,999$)\cite{chen2015racial}, and MrOS ($n=2,807$)\cite{blackwell2011associations} formed the development pool. Participant-level training, validation, and internal-test subsets followed a 6:2:2 split. SHHS ($n=5,793$)\cite{quan1997sleep} was held out from all pretraining, adaptation, model selection, and hyperparameter tuning. The independent BZ-CPAP cohort comprised 500 participants, each with one pre-treatment and one post-treatment recording, yielding 1,000 recordings analyzed as 500 matched pairs. The analysis involving the BZ-CPAP cohort received institutional ethics approval (approval no. 2026-KY-333). Cohort characteristics and partition details are reported in Supplementary Section~\ref{app:datasets} and Supplementary Tables~\ref{tab:dataset_baseline} and \ref{tab:split_distribution}.

\subsection*{SDI-3D Coordinate and Trajectory Construction}
The CNN--Transformer backbone was adapted from the previously reported single-lead ECG sleep foundation architecture\cite{xie2026holtertosleepaienabledrepurposingsinglelead} and pretrained for this study only on CFS, MESA, and MrOS. Pairwise NREM ranking produced the Body sleep-depth coordinate while excluding REM from the ordering objective; REM/non-REM discrimination produced the Brain sleep-depth coordinate, and wake/non-wake classification served as an auxiliary objective. The two outputs were normalized to $[0,1]$ and ordered across the night. Eight prespecified descriptors summarized their joint trajectory, and an outcome-agnostic masked bidirectional gated recurrent unit encoder produced eight learned embeddings. The embeddings used no disease, phenotype, conventional sleep, or survival labels. The complete network diagram is provided in Supplementary Figure~\ref{fig:your_sleep_flow}; losses, hyperparameters, descriptor equations, and embedding definitions appear in Supplementary Methods~\ref{app:implementation} and \ref{app:representation}.

\subsection*{Coordinate and Incremental Representation Evaluation}
Participant-level PCA assessed linear coordinate reducibility in 5,781 SHHS participants using within-night standardized sleep epochs; sensitivities varied epoch selection and scaling. Within-participant ECG-output correlations and PSG-marker probes used aligned 30-second epochs. Nested linear models adjusted for linear, quadratic, and cubic overnight time trends and, for NREM EEG analyses, sleep stage. Conditional partial $R^2$ quantified the increment from adding one coordinate after the other, with paired Wilcoxon signed-rank comparisons.

Five participant-level feature sets were evaluated on identical stratified five-fold splits: SDI-6, handcrafted trajectory descriptors, learned embeddings, their fused representation, and SDI-6 plus the fused representation. Fixed XGBoost probes were used for all comparisons. Pooled out-of-fold AUC was primary; 2,000 paired participant-bootstrap samples estimated differences and 95\% confidence intervals, with Benjamini--Hochberg correction across the prespecified comparison family. Frozen transfer trained on pooled CFS--MrOS data and was applied once to SHHS.

The clinical outcome probes used cohort-specific source variables from CFS, MrOS, and SHHS. Definitions of cardiovascular disease, hypertension, diabetes, obstructive sleep apnea (OSA), sleep quality, and insomnia are provided in Supplementary Section~\ref{app:clinical_definitions}.

\subsection*{Phenotype, Survival, and Intervention Analyses}
Within each cohort, the 16 SDI-3D biomarkers were standardized and entered into a full-covariance Gaussian mixture model with $K=2$, 50 initializations, and covariance regularization of $10^{-6}$. Clinical outcomes, conventional sleep measures, and survival variables were excluded. The component with the larger standardized sum of transition rate and trajectory length was labeled fragmented; the other was labeled relatively preserved. Assignments below 0.70 posterior probability were flagged but retained, and clustering was repeated independently by cohort.

Continuous clinical contrasts used Cohen's $d$ with participant-bootstrap confidence intervals. Binary associations used binomial generalized linear models adjusted for age, body mass index, and sex when nonconstant; 500 bootstrap samples provided confidence intervals. A CFS sensitivity analysis used family-clustered robust standard errors. SHHS Kaplan--Meier and Cox analyses considered all-cause, coronary heart disease, and cardiovascular mortality. The final Cox model adjusted for age, sex, race, body mass index, smoking, diabetes, apnea--hypopnea index, and total sleep time. Paired BZ-CPAP changes used two-sided Wilcoxon signed-rank tests, paired rank-biserial effect sizes, and Benjamini--Hochberg correction. All reported associations are observational unless explicitly derived from the paired intervention comparison.

\subsection*{Real-World Home Monitoring}
The patch-based ambulatory ECG monitoring system (WenXinWuYang\textsuperscript{\textregistered}) integrates wearable ECG acquisition, automated analysis, and cardiologist review. ECG signals are recorded in a modified Lead II configuration using a chest-worn ambulatory ECG recorder (E-PC01; Anhui Medical Device Registration No.~20232070001) and processed by the AI-ECG Analysis System (Universal Smart ECG System; Anhui Medical Device Registration No.~20222210251), supported by CardioLearn\textsuperscript{\textregistered} cloud services. Both the ECG recorder and analysis software are registered as Class~II medical devices in China. The system supports specialist review by cardiologists from Grade~IIIA hospitals, thereby integrating ambulatory ECG acquisition, AI-assisted analysis, and professional interpretation. In this study, the system was used to acquire long-duration single-lead ECG under routine home conditions and to support ECG-SDI-based SDI-3D analysis and structured report generation.
\section*{DISCUSSION}
SDI-3D addressed a specific limitation of the one-dimensional SDI and ECG-SDI formulations: REM cannot be positioned naturally on their NREM-ordered scalar axis\cite{zhou2025continuous,xie2026ecg}. Across independent validation and downstream analyses, the Body and Brain sleep-depth coordinates retained complementary information, their trajectory biomarkers added outcome-dependent information beyond SDI-6, exploratory clustering identified clinically distinct sleep-organization patterns associated with mortality in SHHS, and paired CPAP comparisons detected treatment-related trajectory changes. An end-to-end home-monitoring demonstration additionally showed the operational feasibility of trajectory reconstruction and structured reporting outside the sleep laboratory. Individual cases further illustrated heterogeneity in joint-coordinate geometry and temporal organization.

SDI and ECG-SDI established that continuous one-dimensional sleep-depth estimation is feasible from multichannel PSG and single-lead ECG, respectively\cite{zhou2025continuous,xie2026ecg}. SDI-3D contributes a different step: it targets their shared scalar formulation's REM-positioning problem by separating the NREM ordering used in SDI/ECG-SDI from the complementary Brain sleep-depth output learned through REM/non-REM discrimination. The Body and Brain sleep-depth coordinates are ECG-derived proxy representations, not native dimensions of cortical physiology. Accordingly, this study does not demonstrate that sleep has an intrinsic two-dimensional physiological manifold.

The convergence of PCA and cross-modal PSG probes supports retaining both outputs rather than compressing them into one scalar. The incremental comparison with SDI-6 indicates that joint trajectory organization contains information beyond conventional scalar summaries, while the negative insomnia transfer result shows that extra dimensions do not guarantee generalization. The fragmented phenotype connected that organization to subjective sleep and prognosis, although it remains an exploratory analytic construct. Paired CPAP changes further suggest that the biomarkers can register within-person intervention-related variation; they do not establish which changes mediate symptoms or long-term outcomes.

Several limitations bound interpretation. ECG in the principal cohorts was extracted from laboratory PSG rather than acquired from consumer wearables; participants were predominantly middle-aged or older; outcome definitions varied across cohorts; and cohort-specific GMMs did not provide a universal assignment boundary. The supervised coordinates inherit stage-label uncertainty, and associations with PSG markers do not establish physiological ground truth. Clinical and survival findings are observational, while the uncontrolled paired CPAP analysis cannot demonstrate causality or normalization. The home-monitoring example establishes technical feasibility only, without simultaneous PSG or prespecified diagnostic endpoints.

Nevertheless, low-burden single-lead ECG from patches and compatible wearable devices could support longitudinal home monitoring. Translation requires prospective validation on wearable-grade signals, repeated-night reliability assessment, harmonized outcomes, locked external models, and treatment studies linking trajectory changes to adherence, symptoms, conventional sleep measures, and long-term clinical benefit.

SDI-3D extends continuous sleep indexing from a scalar depth estimate to a complementary Body--Brain trajectory. Its value lies in the additional organization it makes measurable, within the boundaries of an ECG-derived supervised proxy that still requires prospective clinical validation.
\section*{RESOURCE AVAILABILITY}
\subsection*{Lead contact}
Requests for further information, raw data, models, and code should be directed to the corresponding authors: Shenda Hong (\href{mailto:hongshenda@pku.edu.cn}{hongshenda@pku.edu.cn}) and Yuxi Zhou (\href{mailto:joy\_yuxi@pku.edu.cn}{joy\_yuxi@pku.edu.cn}).

\subsection*{Materials availability}
No novel biological reagents, custom lab specimens or proprietary experimental materials were generated for this study. All analyses are performed on publicly accessible clinical cohort datasets.

\subsection*{Data and code availability}
All ECG preprocessing pipelines, training scripts, hyperparameter configuration files, and experimental analysis code are publicly available at \url{https://github.com/PKUDigitalHealth/SDI-3D}. 

\section*{ACKNOWLEDGMENTS}
The authors sincerely thank all participants, clinical staff, and research investigators who contributed to the Cleveland Family Study (CFS), Multi-Ethnic Study of Atherosclerosis (MESA), Osteoporotic Fractures in Men (MrOS) Sleep Study, and Sleep Heart Health Study (SHHS).

The Cleveland Family Study (CFS) was supported by grants from the National Institutes of Health (HL46380, M01 RR00080-39, T32-HL07567, RO1-46380).

The Multi-Ethnic Study of Atherosclerosis (MESA) Sleep Ancillary study was funded by NIH-NHLBI Association of Sleep Disorders with Cardiovascular Health Across Ethnic Groups (RO1 HL098433). MESA is supported by NHLBI funded contracts HHSN268201500003I, N01-HC-95159, N01-HC-95160, N01-HC-95161, N01-HC-95162, N01-HC-95163, N01-HC-95164, N01-HC-95165, N01-HC-95166, N01-HC-95167, N01-HC-95168 and N01-HC-95169 from the National Heart, Lung, and Blood Institute, and by cooperative agreements UL1-TR-000040, UL1-TR-001079, and UL1-TR-001420 funded by NCATS.

The National Heart, Lung, and Blood Institute provided funding for the ancillary MrOS Sleep Study, ``Outcomes of Sleep Disorders in Older Men,'' under the following grant numbers: R01 HL071194, R01 HL070848, R01 HL070847, R01 HL070842, R01 HL070841, R01 HL070837, R01 HL070838, and R01 HL070839.

The Sleep Heart Health Study (SHHS) was supported by National Heart, Lung, and Blood Institute cooperative agreements U01HL53916 (University of California, Davis), U01HL53931 (New York University), U01HL53934 (University of Minnesota), U01HL53937 and U01HL64360 (Johns Hopkins University), U01HL53938 (University of Arizona), U01HL53940 (University of Washington), U01HL53941 (Boston University), and U01HL63463 (Case Western Reserve University).

The National Sleep Research Resource was supported by the National Heart, Lung, and Blood Institute (R24 HL114473, 75N92019R002).

This work was also supported by the Beijing Nova Program (202604841257).

\section*{AUTHOR CONTRIBUTIONS}
Qingshuo Zhao, Donglin Xie, Songchi Zhou, and Shenda Hong contributed to the conception and design of the study, methodological development, data analysis, and manuscript preparation. Jingyu Wang provided the BZ--CPAP cohort data and clinical support. Deyun Zhang provided data acquired using the WenXinWuYang device and related technical support. Yuxi Zhou, Xu Cheng, and Shengyong Chen contributed to methodological discussions and manuscript revision. Thomas Penzel and Shenda Hong supervised the project, provided overall technical and academic guidance, and critically reviewed and revised the manuscript. All authors reviewed and approved the final manuscript.

\section*{DECLARATION OF INTERESTS}
Deyun Zhang is an employee of HeartVoice Medical Technology. All other authors declare no competing interests.
\newpage
\bibliography{reference}

\newpage
\clearpage
\appendix
\setcounter{figure}{0}\renewcommand{\thefigure}{S\arabic{figure}}
\setcounter{table}{0}\renewcommand{\thetable}{S\arabic{table}}
\section*{SUPPLEMENTARY INFORMATION}
\section{Dataset Characteristics and Data Partitioning}
\label{app:datasets}

CFS, MESA, and MrOS constituted the internal development dataset. A total of 5,832 participant-level recordings were initially available across these three cohorts. We excluded 300 recordings because of inadequate ECG/PSG signal quality or missing fields required for model development and analysis. The remaining 5,532 eligible participants formed the final post-quality-control development pool reported in Table~\ref{tab:dataset_baseline}. This pool was subsequently partitioned at the participant level into training, validation, and internal test sets in a 6:2:2 ratio, as reported in Table~\ref{tab:split_distribution}. Thus, the three subsets in Table~\ref{tab:split_distribution} are non-overlapping partitions of the same 5,532-participant development pool rather than separate cohorts. SHHS was processed separately and remained fully excluded from model development, model selection, and hyperparameter tuning; it was used only for held-out external validation.

\begin{table}[!htbp]
  \centering
  \caption{\textbf{Post-quality-control cohort demographics}. 
  The CFS, MESA, and MrOS sample sizes represent the 5,532 eligible participants retained after excluding 300 recordings with inadequate signal quality or missing required fields. These three cohorts constituted the internal development dataset. SHHS was maintained as a separate, fully held-out external validation cohort. MrOS enrolled men only.}
  \begin{tabular}{lccccc}
    \toprule
    Dataset & $n$ & Female (\%) & Age & BMI & AHI \\
    \midrule
    CFS  & 726  & 54.96 & $41.4 \pm 19.4$ & $32.4 \pm 9.5$ & $10.20 \pm 18.52$ \\
    MESA & 1999 & 53.43 & $69.3 \pm 9.1$  & $28.7 \pm 5.6$ & $14.86 \pm 16.73$ \\
    MrOS & 2807 & 0.00  & $76.4 \pm 5.5$  & $27.2 \pm 3.8$ & $13.74 \pm 14.36$ \\
    SHHS & 5793 & 52.40 & $63.1 \pm 11.2$ & $28.2 \pm 5.1$ & $10.2 \pm 13.6$ \\
    \bottomrule
  \end{tabular}
  \label{tab:dataset_baseline}
\end{table}

\begin{table}[!htbp]
  \centering
  \caption{\textbf{Internal partitioning of the post-quality-control development dataset}. 
  The 5,532 eligible participants from CFS, MESA, and MrOS were randomly assigned at the participant level to training, validation, and internal test sets in a 6:2:2 ratio, with stratification to preserve the age, BMI, and AHI distributions. SHHS was not included in any of these partitions and was used only for held-out external validation.}
  \begin{tabular}{lcccc}
    \toprule
    Development split & $n$ & Age & BMI & AHI \\
    \midrule
    Training      & 3318 & $62.8 \pm 20.8$ & $28.6 \pm 6.8$ & $13.59 \pm 15.70$ \\
    Validation    & 1106 & $62.9 \pm 20.8$ & $28.5 \pm 6.7$ & $13.86 \pm 15.75$ \\
    Internal test & 1108 & $62.5 \pm 20.9$ & $28.6 \pm 6.8$ & $14.08 \pm 16.56$ \\
    Overall       & 5532 & $62.8 \pm 20.8$ & $28.6 \pm 6.8$ & $13.68 \pm 15.90$ \\
    \bottomrule
  \end{tabular}
  \label{tab:split_distribution}
\end{table}

\section{Cohort-Specific Clinical Outcome Definitions}
\label{app:clinical_definitions}

Clinical outcome analyses used the source variables and classification rules listed below. OSA was defined using an apnea--hypopnea index threshold of at least 5 events per hour. For sleep-quality and insomnia analyses, only participants meeting an explicit case or control definition were included; participants with intermediate values, discordant responses, or missing required fields were excluded from the corresponding binary analysis. For binary source variables, the documented cohort coding for presence versus absence of the condition was used.

\begin{table}[H]
  \centering
  \footnotesize
  \caption{\textbf{Clinical outcome definitions in the Cleveland Family Study (CFS).}}
  \begin{tabularx}{\textwidth}{>{\raggedright\arraybackslash}p{0.16\textwidth} >{\raggedright\arraybackslash}p{0.17\textwidth} X}
    \toprule
    Outcome & Source variable(s) & Definition used in analysis \\
    \midrule
    Cardiovascular disease & \texttt{cvd} & Self-report of a physician diagnosis of cardiovascular disease. \\
    Hypertension & \texttt{htn} & Abnormal blood pressure (systolic blood pressure $>140$ mmHg or diastolic blood pressure $>90$ mmHg) or use of antihypertensive medication. \\
    Diabetes & \texttt{diadiag} & Physician-diagnosed diabetes. \\
    OSA & \texttt{ahi\_a0h4} & \texttt{ahi\_a0h4} $\geq 5$ events/h. The index was defined as apneas with no oxygen-desaturation threshold, with or without arousal, plus hypopneas with $>30\%$ flow reduction and $\geq 4\%$ oxygen desaturation, with or without arousal, per hour of sleep from type I polysomnography. \\
    Sleep quality & \texttt{slpqua}, \texttt{desslp} & \texttt{slpqua}: ``Rate the overall quality of your sleep last night?''; \texttt{desslp}: ``How would you describe your sleep last night?'' Good sleep quality was defined as \texttt{slpqua} $\leq 2$ and \texttt{desslp} $\leq 2$; poor sleep quality was defined as \texttt{slpqua} $\geq 5$ and \texttt{desslp} $\geq 4$. \\
    Insomnia & \texttt{easlp}, \texttt{difbak} & \texttt{easlp}: ``How easy was it for you to fall asleep last night?''; \texttt{difbak}: ``Have difficulty falling back to sleep?'' Insomnia was defined as \texttt{easlp} $>4$ and \texttt{difbak}=1; absence of insomnia was defined as \texttt{easlp} $\leq 3$ and \texttt{difbak}=0. \\
    \bottomrule
  \end{tabularx}
  \label{tab:cfs_clinical_definitions}
\end{table}

\begin{table}[H]
  \centering
  \footnotesize
  \caption{\textbf{Clinical outcome definitions in the Osteoporotic Fractures in Men Study (MrOS).}}
  \begin{tabularx}{\textwidth}{>{\raggedright\arraybackslash}p{0.16\textwidth} >{\raggedright\arraybackslash}p{0.17\textwidth} X}
    \toprule
    Outcome & Source variable(s) & Definition used in analysis \\
    \midrule
    Cardiovascular disease & Not available & Cardiovascular disease was not analyzed in MrOS because a corresponding source variable was unavailable. \\
    Hypertension & \texttt{mhbp} & Positive response to ``Has a doctor or other health care provider ever told you that you had hypertension or high blood pressure?'' \\
    Diabetes & \texttt{mhdiab} & Positive response to ``Has a doctor or other health care provider ever told you that you had diabetes?'' \\
    OSA & \texttt{poahi3} & \texttt{poahi3} $\geq 5$ events/h. The index was defined as all apneas plus hypopneas with $\geq 30\%$ nasal-cannula (or alternative-sensor) reduction and $\geq 4\%$ oxygen desaturation per hour of sleep. \\
    Sleep quality & \texttt{poxqual1}, \texttt{poxqual3} & \texttt{poxqual1}: ``My sleep last night was light or deep?''; \texttt{poxqual3}: ``My sleep last night was restless or restful?'' Poor sleep quality was defined as both scores $\leq 2$; good sleep quality was defined as both scores $\geq 4$. \\
    Insomnia & \texttt{poxfall} & Sleep-onset latency $>40$ min in response to ``How long did it take you to fall asleep at bedtime last night?'' Absence of insomnia was defined as a valid nonmissing latency $\leq 40$ min. \\
    \bottomrule
  \end{tabularx}
  \label{tab:mros_clinical_definitions}
\end{table}

\begin{table}[H]
  \centering
  \footnotesize
  \caption{\textbf{Clinical outcome definitions in the Sleep Heart Health Study (SHHS).}}
  \begin{tabularx}{\textwidth}{>{\raggedright\arraybackslash}p{0.16\textwidth} >{\raggedright\arraybackslash}p{0.17\textwidth} X}
    \toprule
    Outcome & Source variable(s) & Definition used in analysis \\
    \midrule
    Cardiovascular disease & \texttt{any\_cvd} & Any cardiovascular disease since baseline, obtained from the SHHS cardiovascular-disease summary dataset (version 0.20.0). \\
    Hypertension & \texttt{htnderv\_s1} & Hypertension at SHHS Visit 1, according to the SHHS-derived variable. \\
    Diabetes & \texttt{parrptdiab} & History of diabetes at SHHS Visit 1. \\
    OSA & \texttt{ahi\_a0h4} & \texttt{ahi\_a0h4} $\geq 5$ events/h. The index was defined as apneas with no oxygen-desaturation threshold, with or without arousal, plus hypopneas with $>30\%$ flow reduction and $\geq 4\%$ oxygen desaturation, with or without arousal, per hour of sleep from type I polysomnography. \\
    Sleep quality & \texttt{ltdp10}, \texttt{rest10} & Visit-1 morning-survey ratings of light/deep sleep (\texttt{ltdp10}) and restless/restful sleep (\texttt{rest10}). Poor sleep quality was defined as both scores $\leq 2$; good sleep quality was defined as both scores $\geq 4$. \\
    Insomnia & \texttt{diffa10} & Visit-1 morning-survey report of difficulty falling asleep. Insomnia was defined as \texttt{diffa10}=1 and absence of insomnia as \texttt{diffa10}=0. \\
    \bottomrule
  \end{tabularx}
  \label{tab:shhs_clinical_definitions}
\end{table}

\section{Implementation Details for SDI-3D Coordinate Construction}\label{app:implementation}
\begin{figure}[!htbp]
    \centering
    \includegraphics[page=1,width=0.95\textwidth,height=0.78\textheight,keepaspectratio]{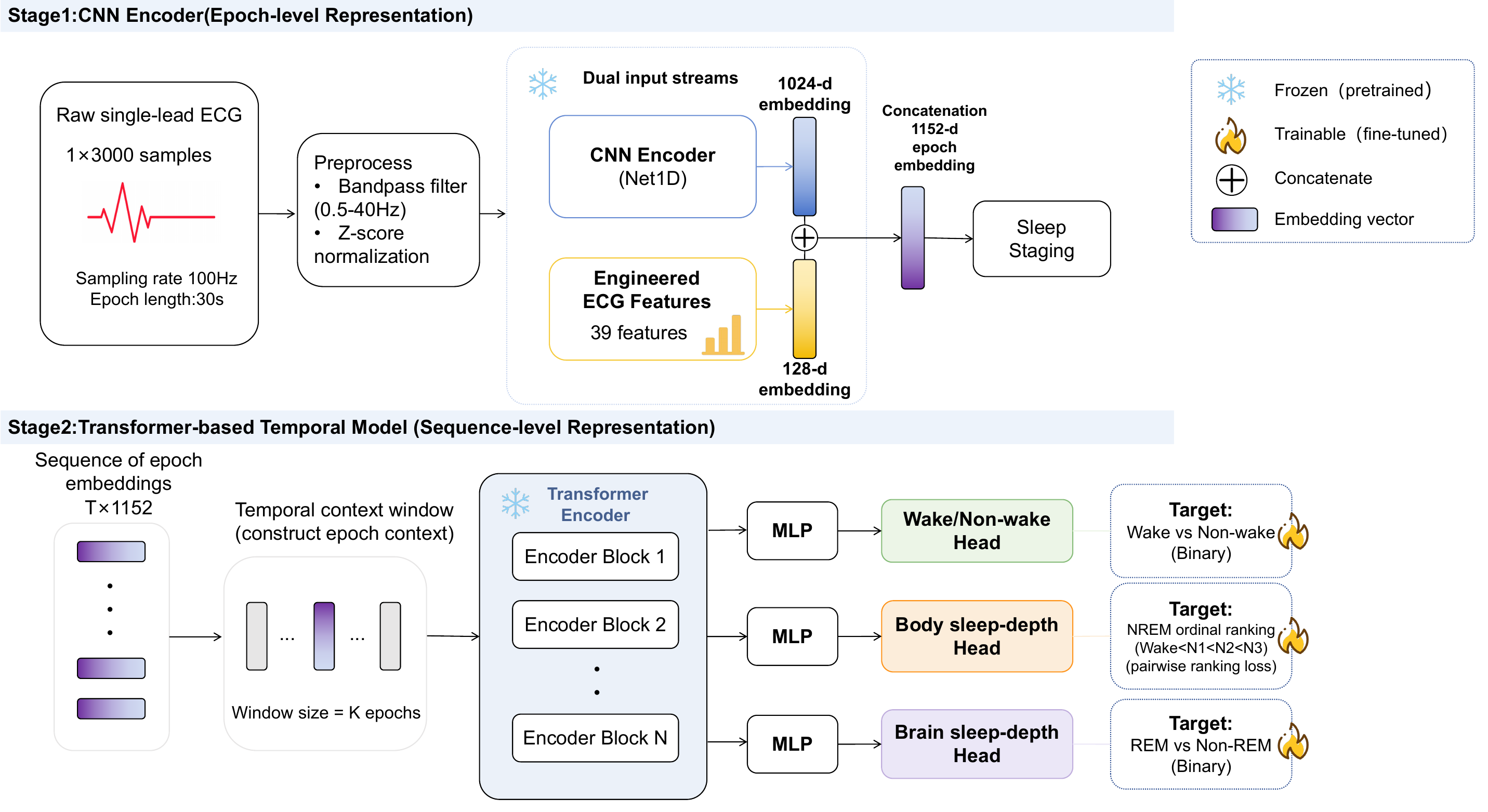}
    \caption{\textbf{Two-stage model architecture.}
Stage 1 combines Net1D features from raw ECG with 39 projected handcrafted features. Stage 2 applies a Transformer to epoch sequences and predicts wake status, a Brain sleep-depth score, and a Body sleep-depth score. The frozen components were pretrained exclusively on CFS, MESA, and MrOS; no SHHS-pretrained weights were used. Snowflakes and flames denote frozen and trainable components during task-specific adaptation.}
    \label{fig:your_sleep_flow}
\end{figure}
\subsection{Network Architecture}
Stage~1 uses Net1D to extract time-domain features from each 30-second raw ECG epoch and a parallel branch to project 39 frequency/time--frequency descriptors through two fully connected layers. Their concatenation forms the epoch embedding. Stage~2 uses a Transformer over adjacent epochs to represent the central epoch, capturing transitions and ultradian organization. The CFS/MESA/MrOS-pretrained encoder and Transformer remain frozen; three lightweight heads replace the output layer.

\subsection{Loss Functions}
In the model adaptation phase, the encoder and Transformer backbone pretrained exclusively on CFS, MESA, and MrOS remain frozen, and only the three newly added task-specific heads are jointly optimized. The total loss function is defined as:
\begin{equation}
\mathcal{L} = \lambda_{\mathrm{wake}}\mathcal{L}_{\mathrm{wake}} + \lambda_{\mathrm{REM}}\mathcal{L}_{\mathrm{REM}} + \lambda_{\mathrm{depth}}\mathcal{L}_{\mathrm{depth}}
\label{eq:total_loss}
\end{equation}
where $\mathcal{L}_{\mathrm{wake}}$ represents the binary classification loss for wake/non-wake recognition, and $\mathcal{L}_{\mathrm{REM}}$ corresponds to the binary classification loss for REM/non-REM recognition. Both losses are implemented via standard binary cross-entropy. The ranking-based loss $\mathcal{L}_{\mathrm{depth}}$ for body sleep-depth estimation follows the pairwise ranking objective presented in the prior PSG-SDI framework \cite{zhou2025continuous}, which imposes ordinal constraints according to conventional sleep stage labels.

In all main experiments, the weights of the three loss terms are set equally:
\begin{equation}
\lambda_{\mathrm{wake}} = \lambda_{\mathrm{REM}} = \lambda_{\mathrm{depth}} = 1
\label{eq:loss_weight}
\end{equation}

\subsection{Implementation Hyperparameters}
Adaptation retains pretraining input settings: 30-second ECG epochs, preprocessing, handcrafted features, and multi-epoch context. Only task-specific heads are updated. Each epoch yields an auxiliary wake probability, a Brain sleep-depth score, and a Body sleep-depth score; the latter two are normalized to $[0,1]$ for trajectory construction.

\section{Trajectory Biomarker Definitions}\label{app:representation}
\subsection*{Trajectory Construction and Descriptors}
\subsubsection*{Quadrant Definition}
To characterize sleep dynamics, the normalized Body--Brain representation plane was partitioned into four quadrants using within-participant thresholds:

\begin{itemize}
\item Q1 ($\text{Body}\ge0.5$, $\text{Brain}\ge0.5$): high values on both coordinates.
\item Q2 ($\text{Body}<0.5$, $\text{Brain}\ge0.5$): low Body and high Brain sleep-depth values.
\item Q3 ($\text{Body}<0.5$, $\text{Brain}<0.5$): low values on both coordinates.
\item Q4 ($\text{Body}\ge0.5$, $\text{Brain}<0.5$): high Body and low Brain sleep-depth values.
\end{itemize}

\subsubsection*{Trajectory Descriptors}

Body and Brain sleep-depth outputs were independently min--max normalized to $[0,1]$ within recording. At epoch $t$,
\[
\mathbf{x}^{(t)}
=
\begin{bmatrix}
p_{\mathrm{Body}}^{(t)} \\
p_{\mathrm{Brain}}^{(t)}
\end{bmatrix},
\qquad t=1,\ldots,T,
\]
where $T$ denotes the number of valid 30-second epochs. The recording duration in hours was
\[
H=\frac{30T}{3600}.
\]
The displacement vector between consecutive epochs was defined as
\[
\Delta\mathbf{x}^{(t)}
=
\mathbf{x}^{(t+1)}-\mathbf{x}^{(t)},
\qquad t=1,\ldots,T-1.
\]

\paragraph{Sleep State Transition Rate (SSTR).}
SSTR quantifies the frequency of transitions between consecutive thresholded Body-coordinate states:
\[
\mathrm{SSTR}
=
\frac{1}{H}
\sum_{t=1}^{T-1}
\mathbf{1}
\left[
s_{\mathrm{Body}}^{(t)}
\neq
s_{\mathrm{Body}}^{(t+1)}
\right],
\]
where $s_{\mathrm{Body}}^{(t)}$ denotes the thresholded Body-coordinate state assigned at epoch $t$, and $H$ denotes the total recording duration in hours.

\paragraph{Confidence-Weighted Sleep Depth (CWSD).}
CWSD represents the Body-coordinate NREM-depth-related score weighted by the extremity of the Brain sleep-depth output. The weight at epoch $t$ was defined as the normalized distance of the Brain sleep-depth value from $0.5$:
\[
c^{(t)}
=
2\left|
p_{\mathrm{Brain}}^{(t)}-0.5
\right|.
\]
CWSD was then calculated as
\[
\mathrm{CWSD}
=
\frac{
\sum_{t=1}^{T}
c^{(t)}p_{\mathrm{Body}}^{(t)}
}{
\sum_{t=1}^{T}c^{(t)}
}.
\]
Epochs with Brain sleep-depth values close to either 0 or 1 therefore contributed more strongly than epochs with values close to 0.5.

\paragraph{Trajectory Length (TDTL).}
TDTL quantifies the cumulative distance travelled by the overnight trajectory in the normalized Body--Brain representation plane. It was calculated per hour as
\[
\mathrm{TDTL}
=
\frac{1}{H}
\sum_{t=1}^{T-1}
\left\|
\Delta\mathbf{x}^{(t)}
\right\|_2
=
\frac{1}{H}
\sum_{t=1}^{T-1}
\sqrt{
\left(
\Delta p_{\mathrm{Body}}^{(t)}
\right)^2
+
\left(
\Delta p_{\mathrm{Brain}}^{(t)}
\right)^2
}.
\]
Higher TDTL values indicate greater cumulative overnight movement within the Body--Brain representation plane.

\paragraph{Body--Brain Antagonism Index (BBAI).}
BBAI measures the proportion of consecutive epochs in which the Body and Brain sleep-depth coordinate values change in opposite directions:
\[
\mathrm{BBAI}
=
\frac{1}{T-1}
\sum_{t=1}^{T-1}
\mathbf{1}
\left[
\Delta p_{\mathrm{Body}}^{(t)}
\Delta p_{\mathrm{Brain}}^{(t)}
<0
\right].
\]
Higher BBAI values indicate more frequent opposing changes between the two coordinates.

\paragraph{Sleep Trajectory Directional Entropy (STDE).}
STDE quantifies the diversity of movement directions in the Body--Brain representation plane. For every nonzero displacement vector, its direction was calculated using
\[
\theta^{(t)}
=
\operatorname{atan2}
\left(
\Delta p_{\mathrm{Brain}}^{(t)},
\Delta p_{\mathrm{Body}}^{(t)}
\right).
\]
The interval $[-\pi,\pi)$ was divided into $K=12$ equal-width angular bins. If $P_k$ denotes the proportion of valid displacement vectors assigned to bin $k$, STDE was calculated as
\[
\mathrm{STDE}
=
-\sum_{k=1}^{K}P_k\log P_k.
\]
Higher STDE values indicate greater directional diversity, whereas lower values indicate movement concentrated along fewer preferred directions.

\paragraph{Trajectory Occupancy Surface (TOS).}
TOS quantifies the area of the normalized Body--Brain representation plane occupied by the overnight trajectory. It was defined as the area of the convex hull enclosing all valid trajectory points:
\[
\mathrm{TOS}
=
\operatorname{Area}
\left[
\operatorname{ConvHull}
\left(
\left\{
\mathbf{x}^{(t)}
\right\}_{t=1}^{T}
\right)
\right].
\]
Because both coordinates were normalized to $[0,1]$, TOS is dimensionless and ranges from 0 to 1. Higher values indicate broader exploration of the Body--Brain representation plane.

\paragraph{Trajectory Curvature Index (TCI).}
TCI quantifies the average directional change between consecutive trajectory steps. For two consecutive nonzero displacement vectors, the turning angle was defined as
\[
\phi^{(t)}
=
\arccos
\left[
\frac{
\Delta\mathbf{x}^{(t)}
\cdot
\Delta\mathbf{x}^{(t+1)}
}{
\left\|
\Delta\mathbf{x}^{(t)}
\right\|_2
\left\|
\Delta\mathbf{x}^{(t+1)}
\right\|_2
}
\right].
\]
Let
\[
\mathcal{I}
=
\left\{
t:
\left\|
\Delta\mathbf{x}^{(t)}
\right\|_2>0,\,
\left\|
\Delta\mathbf{x}^{(t+1)}
\right\|_2>0
\right\}
\]
denote the set of valid consecutive displacement pairs. TCI was calculated in degrees as
\[
\mathrm{TCI}
=
\frac{180}{\pi|\mathcal{I}|}
\sum_{t\in\mathcal{I}}\phi^{(t)}.
\]
Higher TCI values indicate more pronounced directional changes or reversals, whereas lower values indicate smoother and more persistent trajectories.

\paragraph{State Recurrence Index (SRI).}
SRI measures how frequently the trajectory returns to a previously occupied region of the normalized Body--Brain representation plane. To avoid counting trivial short-lag continuity, epoch pairs separated by no more than a Theiler window of $w=20$ epochs, corresponding to 10 minutes, were excluded. The set of eligible epoch pairs was defined as
\[
\mathcal{P}_w
=
\left\{
(i,j):
1\leq i<j\leq T,\,
j-i>w
\right\}.
\]
Using a Euclidean recurrence radius of $\varepsilon=0.05$, SRI was calculated as
\[
\mathrm{SRI}
=
\frac{
\displaystyle
\sum_{(i,j)\in\mathcal{P}_w}
\mathbf{1}
\left[
\left\|
\mathbf{x}^{(i)}-\mathbf{x}^{(j)}
\right\|_2
\leq\varepsilon
\right]
}{
\left|\mathcal{P}_w\right|
}.
\]
SRI ranges from 0 to 1, with higher values indicating more frequent recurrence to previously occupied Body--Brain states.

All eight descriptors were calculated before linkage to clinical outcomes.

\subsection*{Outcome-Agnostic Learned Trajectory Representation}
\subsubsection*{Trajectory Input and Normalization}
Masked sequence reconstruction used no disease, phenotype, conventional sleep, or survival labels. The raw 30-second input comprised Body sleep-depth score $d_{it}$ and Brain sleep-depth score $b_{it}$:
\[
\mathbf{u}_{it} = [d_{it}, b_{it}]^{\mathsf T}, \qquad t=1,\ldots,T_i,
\]
For variable-length recordings, global normalization used the median and IQR of the CFS--MrOS training subset:
\[
\mathbf{u}^{(g)}_{it} = \frac{\mathbf{u}_{it}-\widetilde{\mathbf{u}}_{\mathrm{train}}}
{\operatorname{IQR}(\mathbf{u}_{\mathrm{train}})}.
\]
Within-night normalization used each participant's median and IQR:
\[
\mathbf{u}^{(w)}_{it} = \frac{\mathbf{u}_{it}-\widetilde{\mathbf{u}}_{i}}
{\operatorname{IQR}(\mathbf{u}_{i})}.
\]
IQRs were floored at $10^{-6}$. The input $\mathbf{x}_{it}=[\mathbf{u}^{(g)}_{it};\mathbf{u}^{(w)}_{it}]\in\mathbb{R}^{4}$ retained between-participant levels and within-night relative dynamics.

\subsubsection*{Masked Sequence Encoding}
Training zero-masked approximately 20\% of valid epochs in random contiguous spans of 5--20 epochs (2.5--10 minutes), requiring contextual reconstruction rather than identity mapping. Mini-batch padding was excluded from attention and loss; packed recurrent operations handled variable lengths.

A shared bidirectional GRU (BiGRU) encoded both coordinates, concatenating directional states:
\[
\mathbf{h}_{it} = [\overrightarrow{\mathbf{h}}_{it};\overleftarrow{\mathbf{h}}_{it}] \in \mathbb{R}^{192},
\]
With 96 hidden units per direction, attention pooling assigned weights to valid epochs:
\[
e_{it}=\mathbf{w}_{a}^{\mathsf T}\mathbf{h}_{it}+b_a, \qquad
\alpha_{it}=\frac{\exp(e_{it})}{\sum_{s\in\mathcal{V}_i}\exp(e_{is})}, \qquad
\overline{\mathbf{h}}_i=\sum_{t\in\mathcal{V}_i}\alpha_{it}\mathbf{h}_{it},
\]
For valid epochs $\mathcal{V}_i$, the pooled representation was projected through a fully connected tanh layer:
\[
\mathbf{z}_i=\tanh(\mathbf{W}_{z}\overline{\mathbf{h}}_i+\mathbf{b}_{z})
\in\mathbb{R}^{8}.
\]
NE1--NE8 jointly encode Body--Brain dynamics and have no prespecified coordinate-wise physiological meanings.

\subsubsection*{Trajectory Reconstruction Objective}
A shared two-layer MLP decoded the participant embedding concatenated with each epoch's BiGRU state:
\[
\widehat{\mathbf{x}}_{it}=
\mathbf{W}_{2}\,\operatorname{GELU}\!\left(
\mathbf{W}_{1}[\mathbf{h}_{it};\mathbf{z}_{i}]+\mathbf{b}_{1}
\right)+\mathbf{b}_{2}.
\]
The four channels were reconstructed using mean squared error only over deliberately masked valid epochs:
\[
\mathcal{L}_{\mathrm{mask}}=
\frac{1}{\sum_i|\mathcal{M}_i|}
\sum_i\sum_{t\in\mathcal{M}_i}
\frac{1}{4}\left\|\widehat{\mathbf{x}}_{it}-\mathbf{x}_{it}\right\|_2^2,
\]
where $\mathcal{M}_i$ is the set of masked epochs for participant $i$. The network was trained for 80 epochs using AdamW (learning rate $10^{-3}$, weight decay $10^{-4}$), a mini-batch size of 16, and gradient-norm clipping at 1.0. A fixed random seed of 42 was used.

\subsubsection*{Internal Representation Learning and External Embedding Extraction}
CFS and MrOS participants were split within cohort into 80\%/10\%/10\% training, validation, and internal-test subsets, then corresponding subsets were combined. Global normalization and encoder weights were fitted only on training data and frozen for validation, internal testing, and one-time SHHS extraction. SHHS entered no normalization fitting, learning, selection, or tuning. One NE1--NE8 vector was exported per participant-night for CFS, MrOS, and SHHS.

\clearpage
\section{Detailed Cohort-Specific Phenotype Results}\label{app:phenotype_details}
Supplementary Tables~\ref{tab:cohort_comparison}, \ref{tab:cohort_comparison_cfs}, and \ref{tab:cohort_comparison_mros} provide the cohort-specific estimates underlying the phenotype summary in main-text Figure~\ref{fig:normal_disturbed}. Statistical conventions are defined in Supplementary Table~\ref{tab:cohort_comparison} and apply to all three tables.
\begin{table}[H]\centering\footnotesize
\caption{\textbf{Characteristics of the SHHS 16-feature components.}
N denotes the relatively preserved component labeled Normal Sleep, and F denotes the Fragmented Sleep component; these are relative analytic labels rather than clinical diagnoses. For continuous variables, N and F are mean $\pm$ standard deviation and ES is Cohen's $d$ (F minus N) with a 95\% bootstrap CI. For binary outcomes, N and F are event/available (percentage), and ES is the age-, BMI-, and sex-adjusted odds ratio with a 95\% bootstrap CI. Raw event denominators may exceed adjusted-model denominators when covariates are missing. MrOS enrolled men only and lacked the CVD outcome.}
\label{tab:cohort_comparison}
\setlength{\tabcolsep}{4pt}\renewcommand{\arraystretch}{1.10}\begin{tabularx}{\linewidth}{>{\raggedright\arraybackslash}Xccc}\toprule
Variable & N ($n=3,469$) & F ($n=2,324$) & ES (95\% CI)\\\midrule
\multicolumn{4}{l}{\textit{Demographics and conventional sleep metrics}} \\
Age (years) & $60.46\pm10.56$ & $67.13\pm11.02$ & 0.62 (0.56, 0.67) \\
BMI (kg/m$^2$) & $28.11\pm5.01$ & $28.24\pm5.21$ & 0.02 ($-0.04$, 0.08) \\
Female, $n$ (\%) & 1,991 (57.4\%) & 1,042 (44.8\%) & -- \\
Sleep efficiency (\%) & $85.10\pm8.21$ & $79.28\pm12.50$ & $-0.57$ ($-0.62$, $-0.52$) \\
Sleep latency (min) & $13.71\pm19.12$ & $14.63\pm22.18$ & 0.04 ($-0.00$, 0.10) \\
\midrule
\multicolumn{4}{l}{\textit{Eight handcrafted phenotyping inputs}} \\
SSTR & $7.89\pm2.79$ & $11.43\pm5.10$ & 0.91 (0.85, 0.97) \\
CWSD & $0.63\pm0.08$ & $0.54\pm0.09$ & $-1.17$ ($-1.23$, $-1.12$) \\
TDTL & $13.55\pm1.41$ & $14.37\pm1.95$ & 0.50 (0.44, 0.55) \\
BBAI & $0.44\pm0.03$ & $0.42\pm0.04$ & $-0.49$ ($-0.55$, $-0.43$) \\
STDE & $2.46\pm0.01$ & $2.45\pm0.02$ & $-0.59$ ($-0.64$, $-0.54$) \\
TOS & $0.63\pm0.04$ & $0.62\pm0.06$ & $-0.02$ ($-0.07$, 0.04) \\
TCI & $111.57\pm2.20$ & $113.12\pm2.74$ & 0.64 (0.58, 0.69) \\
SRI & $0.02\pm0.01$ & $0.02\pm0.01$ & 0.30 (0.25, 0.35) \\
\midrule
\multicolumn{4}{l}{\textit{Eight autoencoder phenotyping inputs}} \\
NE1 & $-0.22\pm0.43$ & $0.38\pm0.45$ & 1.37 (1.31, 1.44) \\
NE2 & $0.05\pm0.39$ & $0.63\pm0.23$ & 1.73 (1.67, 1.78) \\
NE3 & $-0.35\pm0.21$ & $0.04\pm0.30$ & 1.58 (1.52, 1.65) \\
NE4 & $0.32\pm0.27$ & $0.68\pm0.16$ & 1.55 (1.49, 1.60) \\
NE5 & $-0.09\pm0.32$ & $-0.47\pm0.32$ & $-1.22$ ($-1.29$, $-1.16$) \\
NE6 & $0.14\pm0.22$ & $0.50\pm0.25$ & 1.57 (1.51, 1.63) \\
NE7 & $-0.53\pm0.18$ & $-0.44\pm0.19$ & 0.49 (0.43, 0.54) \\
NE8 & $-0.73\pm0.13$ & $-0.23\pm0.28$ & 2.50 (2.43, 2.57) \\
\midrule
\multicolumn{4}{l}{\textit{Clinical outcomes}} \\
OSA & 1,581/3,469 (45.6\%) & 1,389/2,324 (59.8\%) & 1.27 (1.14, 1.44) \\
Poor sleep quality & 661/1,412 (46.8\%) & 489/963 (50.8\%) & 1.40 (1.16, 1.69) \\
Insomnia & 974/3,395 (28.7\%) & 751/2,276 (33.0\%) & 1.24 (1.11, 1.39) \\
Diabetes & 173/3,294 (5.3\%) & 232/2,227 (10.4\%) & 1.44 (1.15, 1.81) \\
CVD & 504/3,019 (16.7\%) & 691/2,018 (34.2\%) & 1.45 (1.26, 1.68) \\
Hypertension & 1,213/3,469 (35.0\%) & 1,257/2,324 (54.1\%) & 1.64 (1.46, 1.84) \\
\bottomrule\end{tabularx}\end{table}

\clearpage
\begin{table}[H]\centering\footnotesize
\caption{\textbf{Characteristics of the CFS 16-feature components.} Definitions and statistical conventions follow Supplementary Table~\ref{tab:cohort_comparison}.}
\label{tab:cohort_comparison_cfs}
\setlength{\tabcolsep}{4pt}\renewcommand{\arraystretch}{1.10}\begin{tabularx}{\linewidth}{>{\raggedright\arraybackslash}Xccc}\toprule
Variable & N ($n=556$) & F ($n=170$) & ES (95\% CI)\\\midrule
\multicolumn{4}{l}{\textit{Demographics and conventional sleep metrics}} \\
Age (years) & $39.29\pm18.71$ & $48.15\pm20.07$ & 0.47 (0.28, 0.66) \\
BMI (kg/m$^2$) & $31.96\pm9.31$ & $33.77\pm10.13$ & 0.19 (0.01, 0.35) \\
Female, $n$ (\%) & 315 (56.7\%) & 84 (49.4\%) & -- \\
Sleep efficiency (\%) & $81.78\pm9.66$ & $68.39\pm16.56$ & $-1.15$ ($-1.36$, $-0.94$) \\
Sleep latency (min) & $16.90\pm23.86$ & $31.41\pm55.26$ & 0.43 (0.26, 0.61) \\
\midrule
\multicolumn{4}{l}{\textit{Eight handcrafted phenotyping inputs}} \\
SSTR & $7.51\pm2.80$ & $7.52\pm5.53$ & 0.00 ($-0.23$, 0.21) \\
CWSD & $0.51\pm0.07$ & $0.45\pm0.13$ & $-0.66$ ($-0.94$, $-0.40$) \\
TDTL & $8.21\pm0.94$ & $9.76\pm2.70$ & 1.00 (0.81, 1.20) \\
BBAI & $0.43\pm0.03$ & $0.41\pm0.05$ & $-0.58$ ($-0.81$, $-0.35$) \\
STDE & $2.44\pm0.02$ & $2.43\pm0.04$ & $-0.46$ ($-0.69$, $-0.24$) \\
TOS & $0.62\pm0.03$ & $0.62\pm0.05$ & $-0.11$ ($-0.33$, 0.10) \\
TCI & $107.85\pm2.61$ & $110.74\pm3.84$ & 0.98 (0.81, 1.17) \\
SRI & $0.04\pm0.02$ & $0.06\pm0.04$ & 0.64 (0.40, 0.84) \\
\midrule
\multicolumn{4}{l}{\textit{Eight autoencoder phenotyping inputs}} \\
NE1 & $0.10\pm0.34$ & $0.17\pm0.41$ & 0.19 (0.00, 0.40) \\
NE2 & $-0.13\pm0.37$ & $0.21\pm0.47$ & 0.85 (0.65, 1.05) \\
NE3 & $-0.17\pm0.15$ & $-0.08\pm0.19$ & 0.56 (0.36, 0.74) \\
NE4 & $0.04\pm0.35$ & $0.55\pm0.27$ & 1.54 (1.37, 1.73) \\
NE5 & $0.15\pm0.21$ & $-0.08\pm0.40$ & $-0.85$ ($-1.11$, $-0.61$) \\
NE6 & $-0.02\pm0.26$ & $0.36\pm0.28$ & 1.44 (1.25, 1.65) \\
NE7 & $-0.24\pm0.26$ & $-0.38\pm0.23$ & $-0.56$ ($-0.72$, $-0.40$) \\
NE8 & $-0.45\pm0.26$ & $0.23\pm0.30$ & 2.53 (2.27, 2.81) \\
\midrule
\multicolumn{4}{l}{\textit{Clinical outcomes}} \\
OSA & 188/556 (33.8\%) & 90/170 (52.9\%) & 1.44 (0.96, 2.20) \\
Poor sleep quality & 28/184 (15.2\%) & 30/68 (44.1\%) & 3.82 (2.06, 7.57) \\
Insomnia & 25/308 (8.1\%) & 26/93 (28.0\%) & 4.32 (2.19, 7.96) \\
Diabetes & 68/554 (12.3\%) & 30/169 (17.8\%) & 0.84 (0.45, 1.46) \\
CVD & 61/554 (11.0\%) & 28/170 (16.5\%) & 0.85 (0.46, 1.48) \\
Hypertension & 170/556 (30.6\%) & 76/170 (44.7\%) & 1.05 (0.65, 1.61) \\
\bottomrule\end{tabularx}\end{table}

\clearpage
\begin{table}[H]\centering\footnotesize
\caption{\textbf{Characteristics of the MrOS 16-feature components.} Definitions and statistical conventions follow Supplementary Table~\ref{tab:cohort_comparison}.}
\label{tab:cohort_comparison_mros}
\setlength{\tabcolsep}{4pt}\renewcommand{\arraystretch}{1.10}\begin{tabularx}{\linewidth}{>{\raggedright\arraybackslash}Xccc}\toprule
Variable & N ($n=1,919$) & F ($n=888$) & ES (95\% CI)\\\midrule
\multicolumn{4}{l}{\textit{Demographics and conventional sleep metrics}} \\
Age (years) & $75.92\pm5.36$ & $77.35\pm5.63$ & 0.26 (0.19, 0.34) \\
BMI (kg/m$^2$) & $27.02\pm3.61$ & $27.45\pm4.23$ & 0.11 (0.04, 0.21) \\
Female, $n$ (\%) & 0 (0.0\%) & 0 (0.0\%) & -- \\
Sleep efficiency (\%) & $79.90\pm8.82$ & $67.69\pm13.72$ & $-1.15$ ($-1.25$, $-1.06$) \\
Sleep latency (min) & $19.73\pm18.85$ & $31.85\pm39.56$ & 0.44 (0.33, 0.54) \\
\midrule
\multicolumn{4}{l}{\textit{Eight handcrafted phenotyping inputs}} \\
SSTR & $9.29\pm3.40$ & $8.93\pm4.86$ & $-0.09$ ($-0.18$, $-0.01$) \\
CWSD & $0.48\pm0.06$ & $0.39\pm0.09$ & $-1.20$ ($-1.31$, $-1.09$) \\
TDTL & $8.73\pm0.97$ & $9.13\pm1.77$ & 0.31 (0.22, 0.40) \\
BBAI & $0.42\pm0.03$ & $0.39\pm0.03$ & $-0.82$ ($-0.92$, $-0.74$) \\
STDE & $2.44\pm0.01$ & $2.43\pm0.03$ & $-0.55$ ($-0.63$, $-0.47$) \\
TOS & $0.63\pm0.02$ & $0.63\pm0.04$ & 0.09 ($-0.01$, 0.19) \\
TCI & $107.51\pm2.98$ & $109.94\pm3.42$ & 0.78 (0.69, 0.86) \\
SRI & $0.05\pm0.02$ & $0.07\pm0.04$ & 0.85 (0.76, 0.93) \\
\midrule
\multicolumn{4}{l}{\textit{Eight autoencoder phenotyping inputs}} \\
NE1 & $0.24\pm0.31$ & $0.38\pm0.27$ & 0.48 (0.42, 0.55) \\
NE2 & $-0.06\pm0.31$ & $0.02\pm0.39$ & 0.23 (0.15, 0.31) \\
NE3 & $-0.04\pm0.11$ & $0.02\pm0.14$ & 0.51 (0.42, 0.60) \\
NE4 & $-0.05\pm0.25$ & $0.44\pm0.33$ & 1.73 (1.61, 1.85) \\
NE5 & $0.11\pm0.21$ & $-0.27\pm0.30$ & $-1.54$ ($-1.65$, $-1.44$) \\
NE6 & $0.04\pm0.26$ & $0.48\pm0.24$ & 1.69 (1.61, 1.78) \\
NE7 & $-0.01\pm0.21$ & $-0.11\pm0.22$ & $-0.46$ ($-0.54$, $-0.38$) \\
NE8 & $-0.38\pm0.22$ & $0.18\pm0.29$ & 2.34 (2.24, 2.46) \\
\midrule
\multicolumn{4}{l}{\textit{Clinical outcomes}} \\
OSA & 1,573/1,919 (82.0\%) & 749/888 (84.3\%) & 1.10 (0.90, 1.41) \\
Poor sleep quality & 222/871 (25.5\%) & 236/428 (55.1\%) & 3.81 (2.98, 4.99) \\
Insomnia & 287/1,917 (15.0\%) & 282/882 (32.0\%) & 2.63 (2.16, 3.20) \\
Diabetes & 240/1,919 (12.5\%) & 129/887 (14.5\%) & 1.11 (0.86, 1.44) \\
CVD & -- & -- & -- \\
Hypertension & 926/1,919 (48.3\%) & 468/887 (52.8\%) & 1.12 (0.95, 1.32) \\
\bottomrule\end{tabularx}\end{table}
\clearpage
\section{Coordinate Performance and Sensitivity Analyses}\label{app:coordinate_details}
Supplementary Tables~\ref{tab:sleep_performance}--\ref{tab:coordinate_psg_correlations} provide the detailed performance, sensitivity, and correlation results supporting main-text Figure~\ref{fig:depth_distribution} and Table~\ref{tab:coordinate_incremental_r2}.
\begin{table}[!htbp]
  \centering
  \caption{Performance of the model on internal validation and external SHHS cohort}
  \label{tab:sleep_performance}
  \resizebox{\linewidth}{!}{%
  \begin{tabular}{llccc}
    \toprule
    Validation & Task & AUROC (95\% CI) & Accuracy (\%) & F1 (\%) \\
    \midrule
    \multirow{2}{*}{Internal} 
    & Non-REM vs REM & 0.9624 (0.9618--0.9629) & 95.45 & 95.36 \\
    & Wake vs Non-Wake & 0.9759 (0.9756--0.9762) & 93.60 & 93.58 \\
    \midrule
    \multirow{2}{*}{External SHHS} 
    & Non-REM vs REM & 0.8882 (0.8878--0.8886) & 88.04 & 88.23 \\
    & Wake vs Non-Wake & 0.9313 (0.9310--0.9316) & 90.40 & 90.23 \\
    \bottomrule
  \end{tabular}
  }
\end{table}
\begin{table}[!htbp]
\begin{nolinenumbers}
\centering
\caption{Participant-level PCA of Body--Brain coordinate reducibility in SHHS}
\label{tab:pca_dimensionality}
\footnotesize
\renewcommand{\arraystretch}{1.08}
\setlength{\tabcolsep}{3pt}
\begin{tabularx}{\textwidth}{>{\raggedright\arraybackslash}X >{\centering\arraybackslash}p{0.13\textwidth} >{\centering\arraybackslash}p{0.19\textwidth} >{\centering\arraybackslash}p{0.19\textwidth} >{\centering\arraybackslash}p{0.09\textwidth} >{\centering\arraybackslash}p{0.09\textwidth}}
\toprule
Epoch subset & Scaling & PC1 variance, median (IQR) & PC2 variance, median (IQR) & Two PCs for $\geq80\%$, \% & Two PCs for $\geq90\%$, \%\\
\midrule
Sleep (N1--N3 and REM) & Standardized & 59.26\% (54.34--65.72) & 40.74\% (34.28--45.66) & 97.39 & 99.93\\
All labeled epochs & Standardized & 69.01\% (61.27--76.98) & 30.99\% (23.02--38.73) & 82.48 & 97.89\\
NREM (N1--N3) & Standardized & 60.09\% (54.87--66.81) & 39.91\% (33.19--45.13) & 96.97 & 99.95\\
Sleep (N1--N3 and REM) & Unscaled & 74.59\% (68.67--79.83) & 25.41\% (20.17--31.33) & 75.78 & 99.01\\
\bottomrule
\end{tabularx}
\vspace{0.35em}

\begin{minipage}{0.98\textwidth}
\scriptsize
Values summarize within-participant PCA results for 5,781 participants. ``Standardized'' indicates separate within-participant z-standardization of the Body and Brain sleep-depth coordinates before PCA; ``Unscaled'' indicates covariance-matrix PCA on the original normalized scores. In the primary standardized sleep analysis and the standardized NREM analysis, 100\% of participants required two components to retain at least 95\% of the variance.
\end{minipage}
\end{nolinenumbers}
\end{table}
\begin{table}[!htbp]
\begin{nolinenumbers}
\centering
\caption{Dependence between the two coordinates and associations with independent PSG markers in SHHS}
\label{tab:coordinate_psg_correlations}
\footnotesize
\renewcommand{\arraystretch}{1.05}
\setlength{\tabcolsep}{5pt}
\begin{tabularx}{\textwidth}{>{\raggedright\arraybackslash}X c c c >{\raggedright\arraybackslash}X}
\toprule
\multicolumn{5}{l}{\textbf{A. Within-participant dependence between the two coordinates}}\\
\cmidrule(lr){1-5}
Epoch subset & $n$ & \multicolumn{2}{c}{Median Pearson $r$ (IQR)} & $|r|<0.4$, \%\\
\midrule
All sleep & 5,781 & \multicolumn{2}{c}{0.016 ($-0.164$ to 0.207)} & 85.7\\
NREM sleep & 5,781 & \multicolumn{2}{c}{$-0.009$ ($-0.202$ to 0.202)} & 82.7\\
\midrule
\multicolumn{5}{l}{\textbf{B. Associations with independent PSG markers}}\\
\cmidrule(lr){1-5}
PSG marker & Subset & $n$ & Coordinate & Median Pearson $r$ (IQR)\\
\midrule
EEG spectral slope, primary & NREM & 5,781 & Body & $-0.385$ ($-0.508$ to $-0.235$)\\
EEG spectral slope, secondary & NREM & 5,781 & Body & $-0.392$ ($-0.509$ to $-0.240$)\\
EEG relative delta power & NREM & 5,781 & Body & 0.262 (0.118 to 0.391)\\
EOG low-frequency activity & REM & 5,608 & Brain & 0.176 (0.053 to 0.289)\\
EOG RMS & REM & 5,608 & Brain & 0.182 (0.054 to 0.301)\\
EMG high-frequency activity & REM & 5,607 & Brain & $-0.081$ ($-0.210$ to 0.035)\\
\bottomrule
\end{tabularx}
\end{nolinenumbers}
\end{table}
\clearpage
\section{Paired CPAP Comparisons}\label{app:cpap_details}
\begin{figure}[H]
\centering
\makebox[\textwidth][c]{\includegraphics[width=0.96\textwidth,height=0.80\textheight,keepaspectratio]{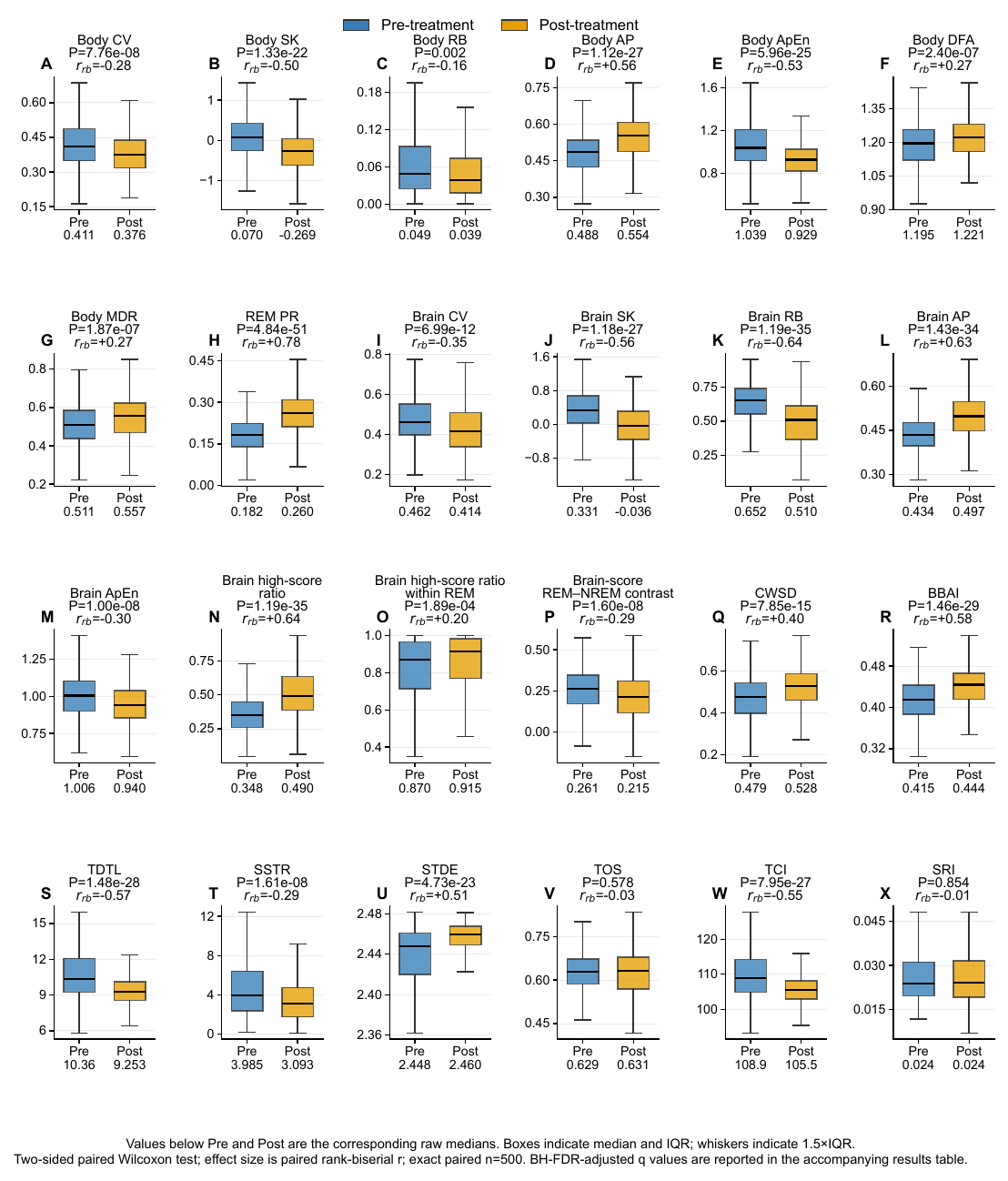}}
\caption{\textbf{Paired changes in Body--Brain trajectory features following CPAP treatment.}
Panels A--G show Body-coordinate features, H--P show Brain-coordinate features, and Q--X show joint-trajectory features for 500 participants, each with one pre-treatment and one post-treatment recording (1,000 recordings; 500 matched pairs). Boxes indicate medians and interquartile ranges, and whiskers extend to 1.5 times the interquartile range. Two-sided paired Wilcoxon signed-rank tests were used, with paired rank-biserial correlation ($r_{\mathrm{rb}}$) reported as the effect size. The displayed $P$ values are unadjusted. Benjamini--Hochberg correction was applied across the 24 comparisons, and all comparisons except TOS and SRI remained significant after correction ($q<0.05$).}
\label{fig:cpap_pre_post}
\end{figure}

\clearpage
\section{Additional Individual Illustrations}\label{app:additional_cases}
These three cases complement the SHHS-200419 illustration retained in the main text. They show distinct forms of Body--Brain trajectory geometry and temporal organization relative to expert-scored sleep stages. The examples are descriptive and do not establish individual diagnostic accuracy, causal effects, or direct neural physiology.

\begin{figure}[H]
\centering
\vspace*{0.8cm}
\includegraphics[width=0.94\textwidth,height=0.32\textheight,keepaspectratio]{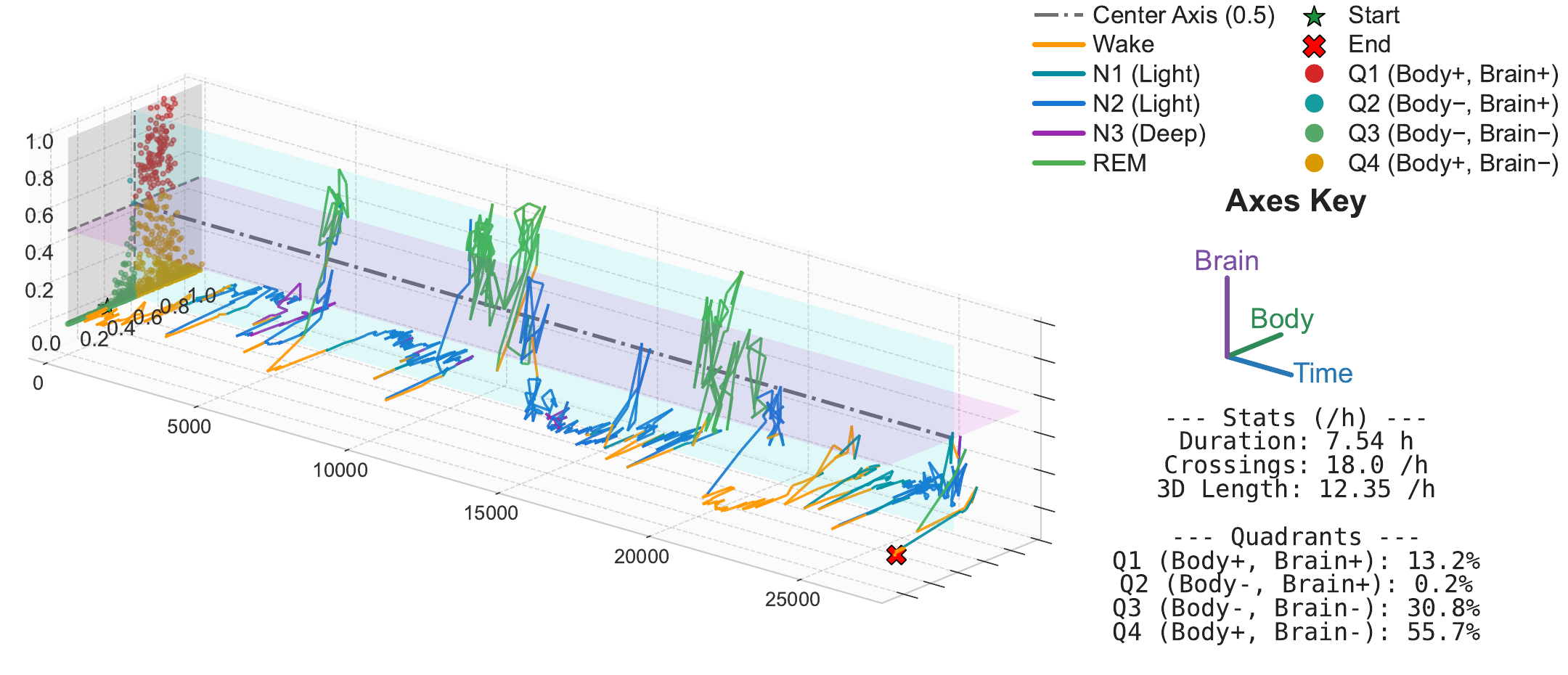}

\vspace{0.5em}

\includegraphics[width=0.98\textwidth,height=0.39\textheight,keepaspectratio]{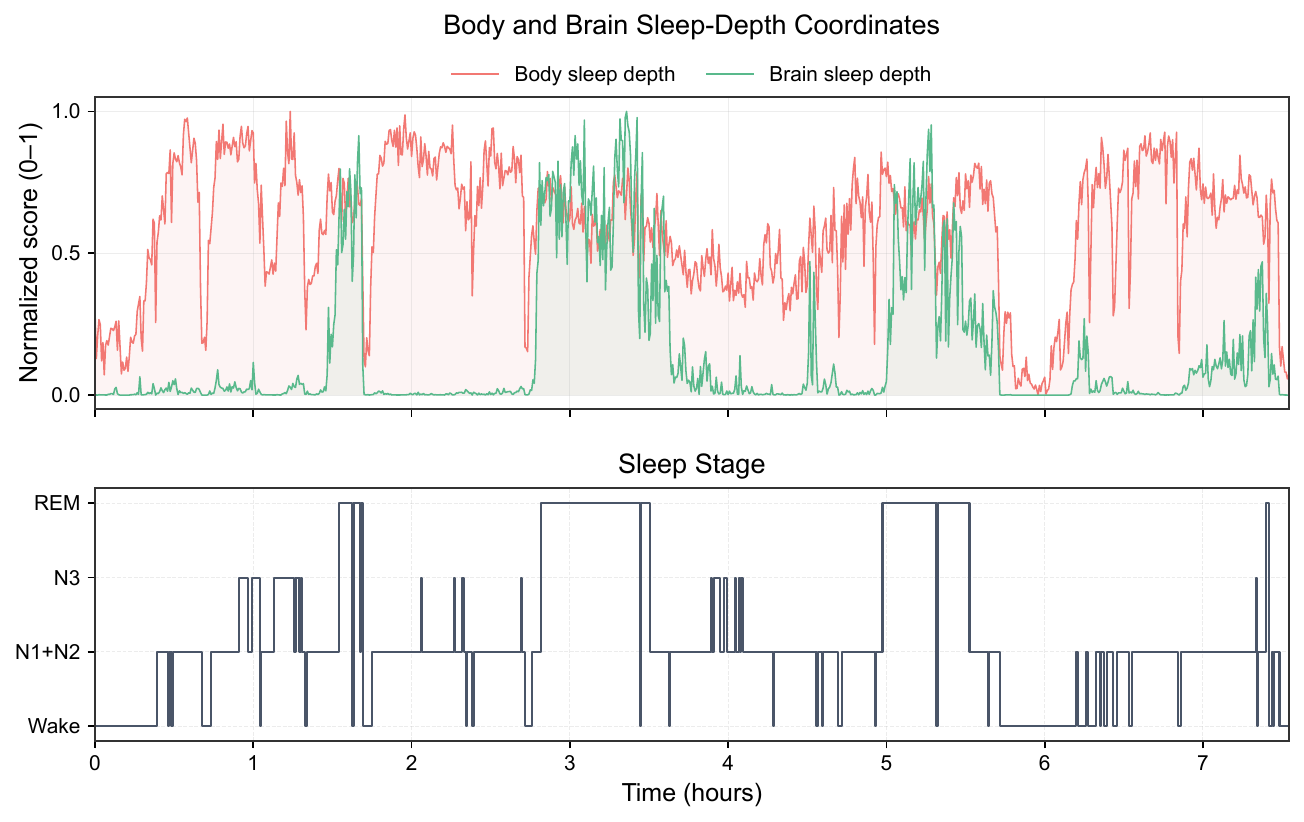}
\caption{\textbf{Additional individual illustration: SHHS-201575.} The three-dimensional Body--Brain trajectory is shown above; the Body and Brain sleep-depth time series and corresponding expert-scored hypnogram are shown below. Relative to the main-text illustration, this case has more dispersed coordinate occupancy, greater low-Body/low-Brain occupancy, and less regularly organized excursions toward higher Brain sleep-depth values.}
\label{fig:similar_sdi_201575}\label{fig:body_rem_201575}
\end{figure}

SHHS-201575 is the insomnia illustration paired with SHHS-200419. The contrast illustrates how broadly comparable sleep-stage hypnograms can coexist with different two-coordinate occupancy and overnight organization. It remains an individual qualitative comparison and does not establish diagnostic separation between healthy sleep and insomnia.

\clearpage
\begin{figure}[H]
\centering
\vspace*{0.8cm}
\includegraphics[width=0.94\textwidth,height=0.32\textheight,keepaspectratio]{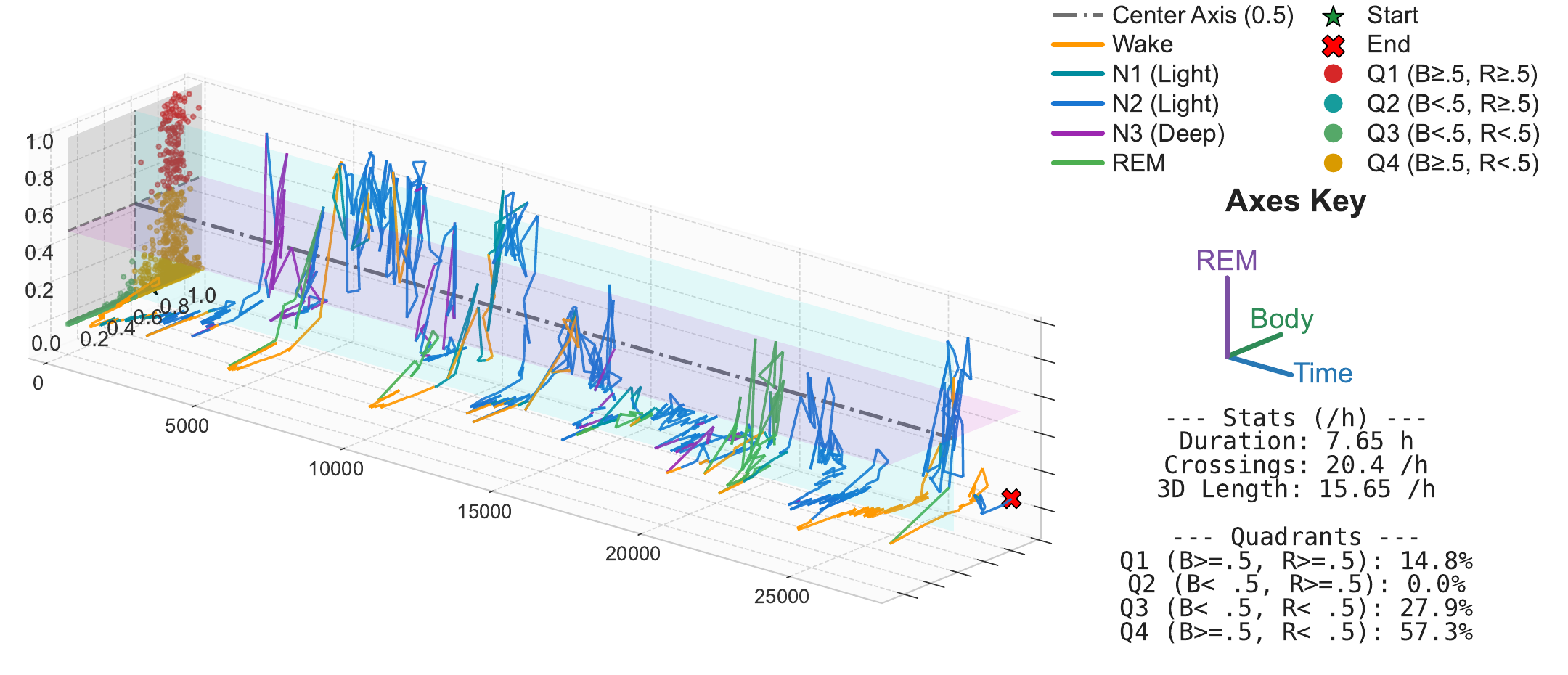}

\vspace{0.5em}

\includegraphics[width=0.98\textwidth,height=0.39\textheight,keepaspectratio]{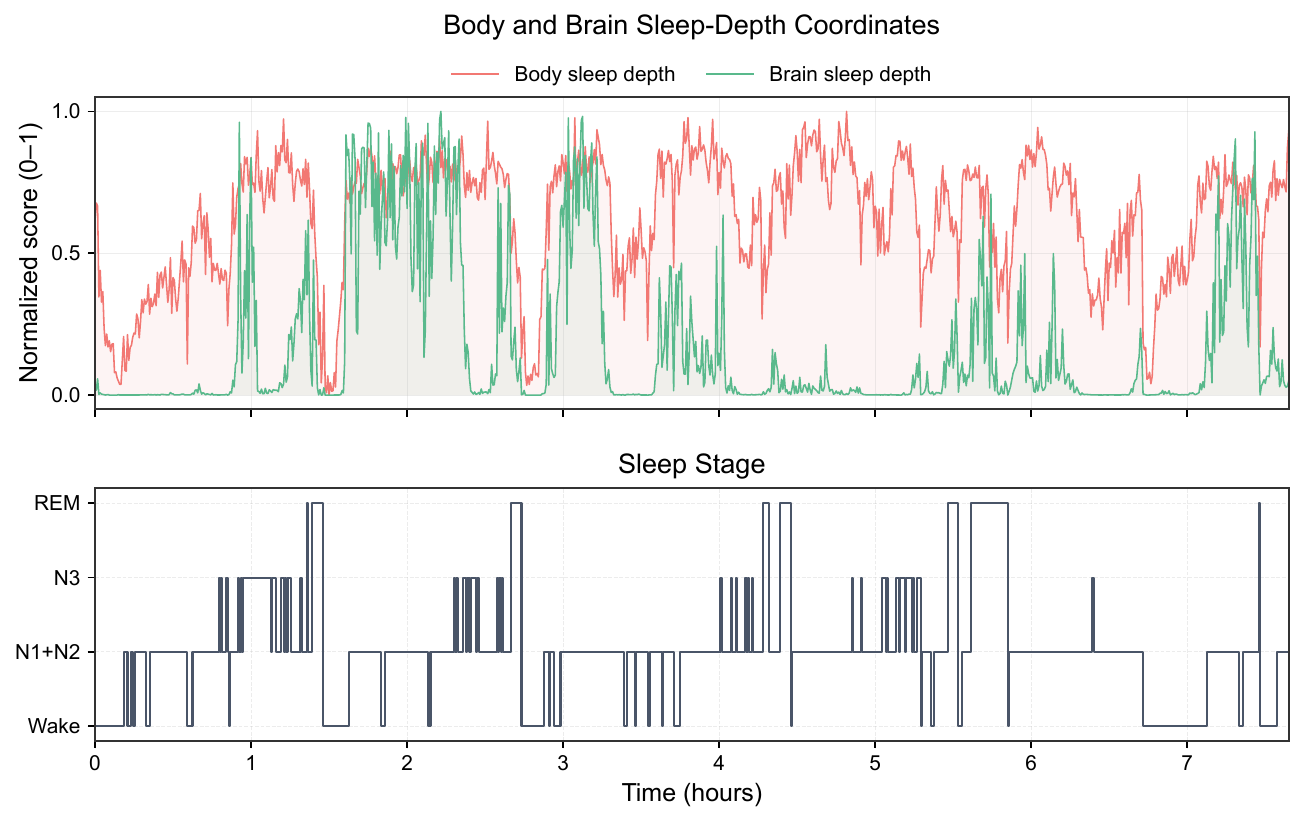}
\caption{\textbf{Additional individual illustration: SHHS-201674.} The three-dimensional Body--Brain trajectory is shown above; the Body and Brain sleep-depth time series and corresponding expert-scored hypnogram are shown below. This case illustrates irregular, sustained elevation of the Brain sleep-depth coordinate across the night.}
\label{fig:sdi_201674}\label{fig:body_rem_201674}
\label{fig:sdi_cases}\label{fig:body_rem_cases}
\end{figure}

SHHS-201674 is a participant with insomnia whose trajectory contains irregular, sustained elevations along the Brain sleep-depth coordinate across the night. These elevations occur with irregular timing rather than as a small number of brief, consistently organized excursions. The example illustrates the additional temporal structure exposed by retaining the Brain sleep-depth coordinate. Because both coordinates are ECG-derived proxies, the displayed pattern should not be interpreted as direct evidence of abnormal neural or cortical physiology.

\clearpage
\begin{figure}[H]
\centering
\vspace*{0.8cm}
\includegraphics[width=0.94\textwidth,height=0.32\textheight,keepaspectratio]{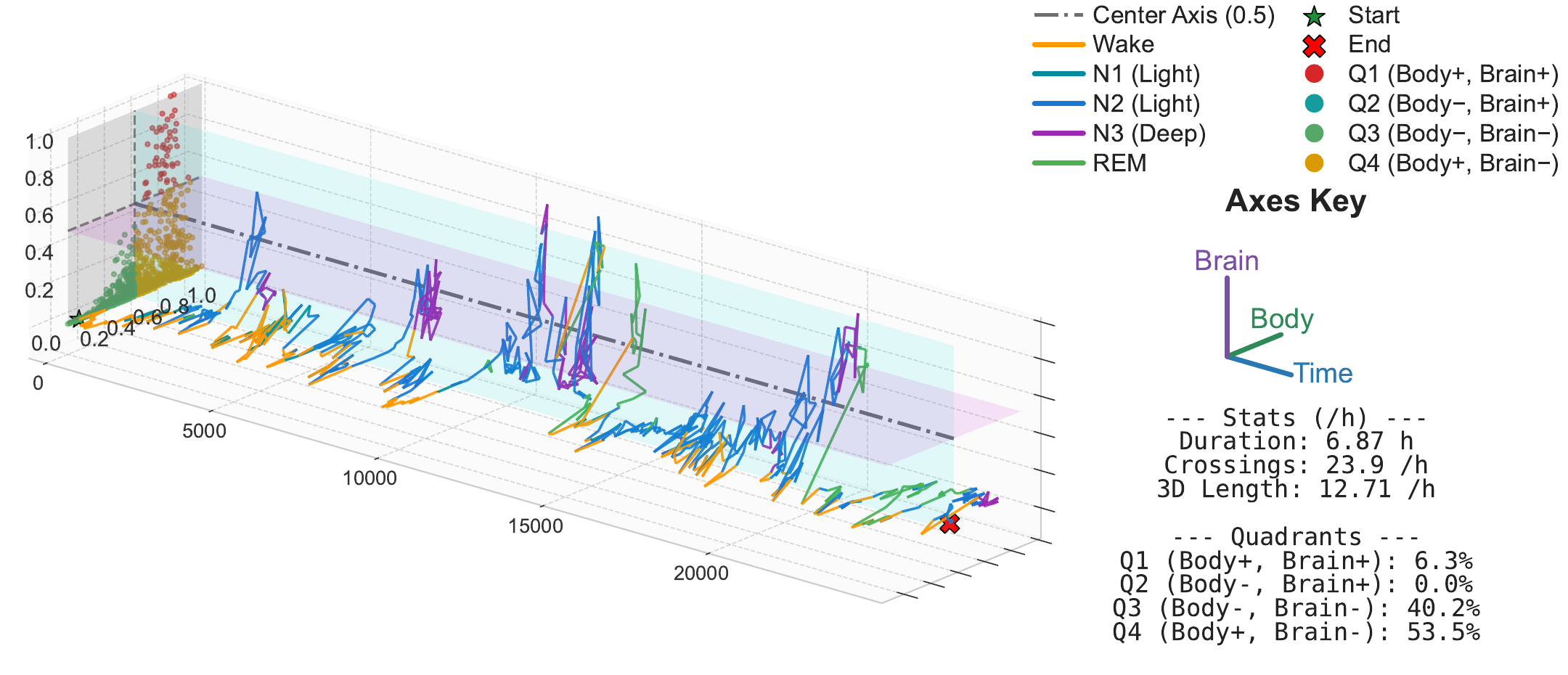}

\vspace{0.5em}

\includegraphics[width=0.98\textwidth,height=0.39\textheight,keepaspectratio]{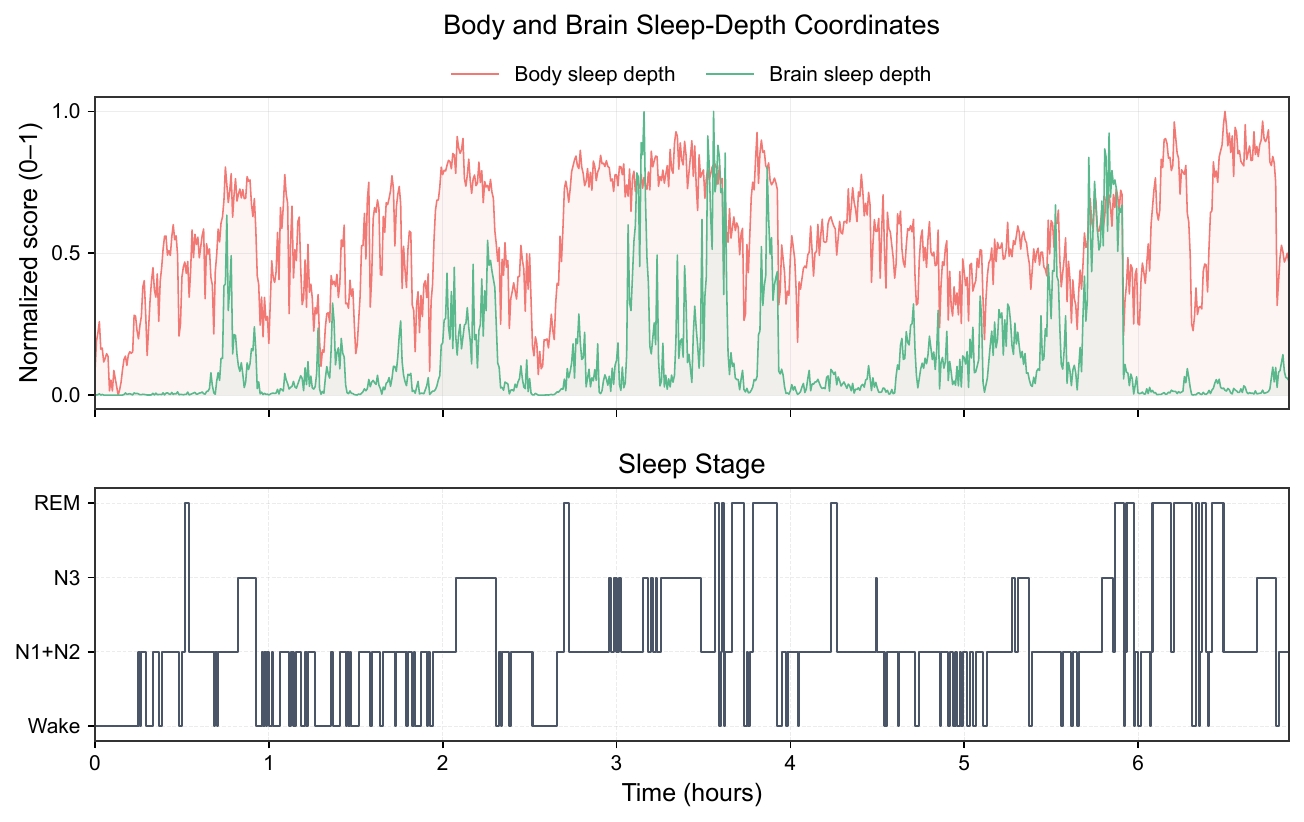}
\caption{\textbf{Additional individual illustration: SHHS-205218.} The three-dimensional Body--Brain trajectory is shown above; the Body and Brain sleep-depth time series and corresponding expert-scored hypnogram are shown below. This case illustrates limited excursions along the Brain sleep-depth coordinate despite periods of higher Body-coordinate organization.}
\label{fig:sdi_205218}\label{fig:body_rem_205218}
\end{figure}

SHHS-205218 shows a different insomnia-associated illustration: Brain sleep-depth values remain comparatively low, with limited excursions into higher Brain-coordinate regions, while the Body coordinate still contains periods of higher organization. This contrast becomes clearer when the joint three-dimensional trajectory and the two coordinate time series are examined together. Together with SHHS-201674, the case demonstrates that reduced Brain-coordinate variation and irregular Brain-coordinate elevation represent visually distinct trajectory patterns. These observations are descriptive and do not assign either pattern a causal or diagnostic interpretation.

\end{document}